\documentclass[10pt,twocolumn]{article}
\usepackage[utf8]{inputenc}
\usepackage{amsmath,amssymb}
\usepackage{graphicx}
\usepackage{textcomp}
\usepackage{cite}
\usepackage{geometry}
\usepackage{microtype}
\usepackage{placeins}
\usepackage[hidelinks]{hyperref}

\title{\bf Integrated Amplification and Multicolor Frequency Conversion in Cr:ZnS and ZnS Waveguides}

\author{Alexander Rudenkov$^{1}$, Vladimir L. Kalashnikov$^{1}$, Christos Grivas$^{1}$,\\ Evgeni Sorokin$^{2,3}$, and Irina T. Sorokina$^{1,2}$\\[0.6em]
{\small\itshape $^{1}$Department of Physics, Norwegian University of Science and Technology, 7034 Trondheim, Norway}\\
{\small\itshape $^{2}$ATLA Lasers AS, Richard Birkelands vei 2B, 7034 Trondheim, Norway}\\
{\small\itshape $^{3}$Institut f\"ur Photonik, TU Wien, Gusshausstrasse 27/387, A-1040 Vienna, Austria}}
\date{}

\begin{document}

\raggedbottom
\maketitle

\begin{abstract}
Laser-inscribed Cr$^{2+}$:ZnS waveguides combine mid-infrared femtosecond amplification and nonlinear frequency conversion in a single guided-wave element. Experiments with 49-fs pulses near 2.316~$\mu$m yield up to 1.8~W of output power, with fundamental spectral broadening from 174 to 305~nm in a 34-mm guide and distinct second, third and fourth harmonic bands. Cascaded amplification and external nonlinear plates provide complementary spectral comparisons, while passive-guide transmission and transverse index measurements constrain the interpretation of the fabricated structures. Guided-mode simulations quantify the interplay between distributed gain, coherent intermodal coupling and harmonic conversion. Increasing the assumed quadratic response from 5 to 20~pm/V raises the harmonic share of guided output from 4.9 to 38.4\%, but reduces fundamental broadening and subsequent energy addition by the prescribed gain. Higher harmonics have progressively larger higher-order-mode fractions and extended picosecond temporal profiles. Longitudinal refinement supports these findings at the intermediate conversion strength. Passive reference ensembles yield energy-weighted fundamental-field coherence of 98.6--99.6\% under 4\% input-energy fluctuations and fixed launch phase; the generated spectral wings need not share this coherence. These results motivate a compact amplifier--frequency-synthesizer architecture and identify absolute coherent harmonic energy as a design criterion. Statistical coherence of the active four-band output, calibrated conversion efficiencies and the optimum active length remain to be established.
\end{abstract}

\section{Introduction}
An integrated source that amplifies an ultrashort pulse and simultaneously generates new optical frequencies can reduce the need for separate amplifier and nonlinear-converter stages. Such an architecture is attractive for broadband spectroscopy, optical frequency transfer and frequency-comb technologies. Supercontinuum (SC) generation is one route to broad spectral coverage \cite{Dudley2006}; an alternative is the simultaneous generation of distinct harmonic bands, provided that their energy, spatial properties and phase stability are suitable for the intended application. Mid-infrared (mid-IR) femtosecond sources are particularly attractive because harmonics can bridge the mid-IR, near-IR and visible spectral regions.

Zinc sulfide (ZnS) is an attractive material platform for mid-IR nonlinear optics. It is a wide-bandgap semiconductor transparent from the visible to around 12~$\mu$m \cite{Klein1986}. ZnS exhibits a relatively high refractive index ($n\approx2.26$ at 2.3~$\mu$m \cite{Klein1986}) and a sizable Kerr nonlinear index ($n_2$ of the order of $10^{-18}$~m$^2$/W near 1~$\mu$m \cite{Adair1989}), making it promising for efficient nonlinear interactions. Unlike highly nonlinear glasses (e.g., chalcogenides), crystalline ZnS can potentially offer lower propagation losses and higher damage thresholds. Being a non-centrosymmetric zinc-blende crystal, ZnS also possesses a large quadratic nonlinearity. In polycrystalline material, the random orientation of the grains enables random quasi-phase matching (RQPM) \cite{BaudrierRaybaut2004}, so that broadband harmonics can accompany the Kerr-driven spectral broadening. Recent advances in ultrafast laser inscription have enabled the fabrication of waveguides, waveguide lasers, and waveguide amplifiers in Cr:ZnS \cite{Sorokin2022,Demesh2023,Rudenkov2025}, opening the door to compact mid-IR sources that combine amplification and nonlinear frequency conversion in a single chip. Cr$^{2+}$-doped II–VI materials such as Cr:ZnS and Cr:ZnSe are among the most attractive gain media for ultrafast lasers in the 2–3~$\mu$m range owing to their broad gain bandwidth and room-temperature operation \cite{Sorokina2004,SorokinaSorokin2015}; femtosecond Cr:ZnS lasers and frequency combs around 2.3–2.5~$\mu$m therefore provide an ideal seed and pump for such systems \cite{Xie2016,Rudenkov2023}.

Multi-octave SC in bulk ZnS is already established: \v{S}uminas et al. obtained spectra extending from 0.4 to 5~$\mu$m using sub-microjoule, 60-fs pulses at 3.6~$\mu$m \cite{Suminas2019}. Of particular relevance to active waveguides, Vasilyev and co-workers demonstrated a 3.4-octave Cr:ZnS source at approximately 50~nJ output energy and 78~MHz \cite{Vasilyev2019}. Their subsequent experimental and field-resolved numerical study attributed efficient conversion in a 9-mm bulk amplifier to the combined action of amplification, spatial and temporal compression, quadratic and cubic interactions and pump-induced thermal focusing \cite{Vasilyev2021}. The bulk geometry in this example is therefore not simply a medium without transverse confinement. The broad fundamental and harmonic spectra overlap and can contribute to one continuous spectrum. The present experiments address a different regime: a permanently inscribed multimode guide with a prescribed transverse structure, lower seed energy, longer pulses and distributed gain. We investigate the conditions for fundamental broadening and the appearance of distinct harmonic bands, not a material-intrinsic SC limit.

Recent results illustrate complementary routes to broadband coherent sources. Dispersion engineering in Ge-rich SiGe waveguides has enabled low-power mid-IR SC generation \cite{Turpaud2025}, while normal-dispersion fluoride fibers have demonstrated low-noise broadening \cite{Rao2026}. In microstructured fibers, appropriately engineered higher-order modes can support coherent SC \cite{Laegsgaard2025}. Experimental measurements of spatial coherence in graded-index multimode fibers \cite{Li2025} and studies of spectral phase noise in normal-dispersion fibers \cite{Marcadier2026} motivate a distinction between spectral smoothness, field reproducibility and spatial correlations. For crystalline platforms, bonded Cr:ZnS-on-sapphire structures \cite{Zhang2026} and polycrystalline ZnS nanowaveguides \cite{Lemoine2026} offer complementary approaches to confinement and nonlinear frequency conversion.

The short-wavelength extension is particularly important for bridging mid-IR sources and near-IR photonics, broadening spectroscopic coverage, and ultimately enabling coherent frequency transfer and octave-based self-referencing. Distinct harmonic bands do not by themselves establish a continuous spectrum or mutual coherence across the bands. Intermodal four-wave mixing (FWM) can provide additional phase-matched spectral channels in few-mode guides \cite{Perret2019}; however, the existence of such channels does not establish that the nonlinear interaction is sufficiently strong to populate them.

\begin{figure*}[t]
\centering\includegraphics[width=0.94\textwidth]{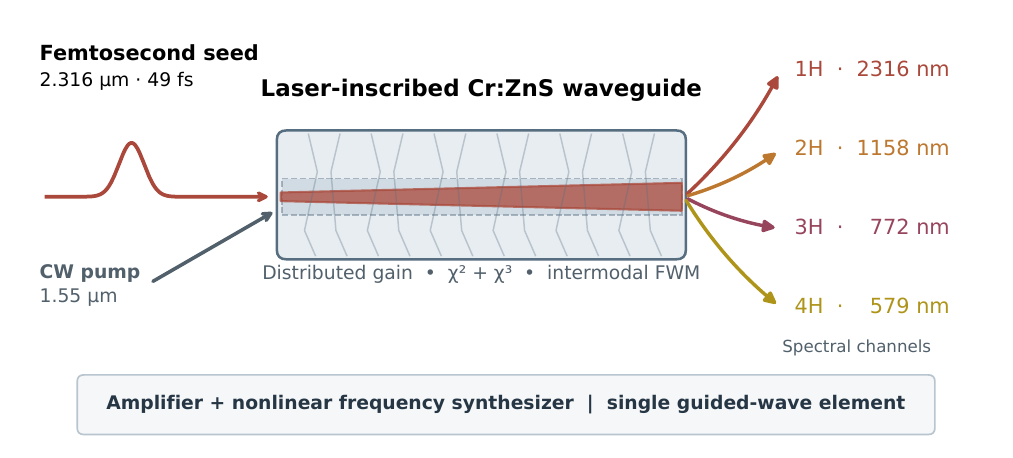}
\caption{Concept of an integrated amplifier and nonlinear frequency synthesizer. A 2.316-$\mu$m femtosecond seed and a 1.55-$\mu$m CW pump enter the laser-inscribed active waveguide. Distributed gain, quadratic and cubic nonlinearity, and intermodal interactions give rise to amplified fundamental radiation and higher harmonics. The labeled output wavelengths are nominal carrier harmonics. The separated colored rays distinguish spectral channels schematically, not measured spatial output ports; grain boundaries and relative beam widths are illustrative. Phase coherence of the active harmonic output has not been measured.}
\label{fig:integrated_source}
\end{figure*}

Figure~\ref{fig:integrated_source} summarizes the integrated amplifier--frequency-synthesizer concept. The earlier Cr:ZnS chirped-pulse waveguide amplifier \cite{Rudenkov2025} established the experimental amplification platform and reported harmonic generation; bulk Cr:ZnS already combines gain and broadband nonlinear conversion \cite{Vasilyev2019,Vasilyev2021}. The contribution here is the mode-resolved comparison of nonlinear propagation in permanently inscribed guides, the competition between gain and frequency conversion, and the consequences for a prospective coherent multicolor source. We use ``frequency synthesizer'' to describe generation of distinct harmonically related bands, not a demonstrated phase-locked or stabilized frequency comb.

Section~\ref{sec:experiment} presents the measured amplification and multicolor spectra. Section~\ref{sec:model} describes the guided-mode propagation and statistical coherence diagnostics. Section~\ref{sec:results} compares fundamental-band and four-band calculations and identifies the effects of distributed gain, coherent intermodal exchange, and nonlinear conversion. The source-design discussion considers usable coherent energy, guide length and excitation wavelength. The passive phase-modulation coherence ensembles (Appendix~\ref{app:coherence}) provide an initial statistical reference, not a test of coherence of the active four-band device.

\section{Experiment}
\label{sec:experiment}

\subsection{Setup and seed pulses}
\begin{figure*}[!t]
    \centering
    \includegraphics[width=\textwidth]{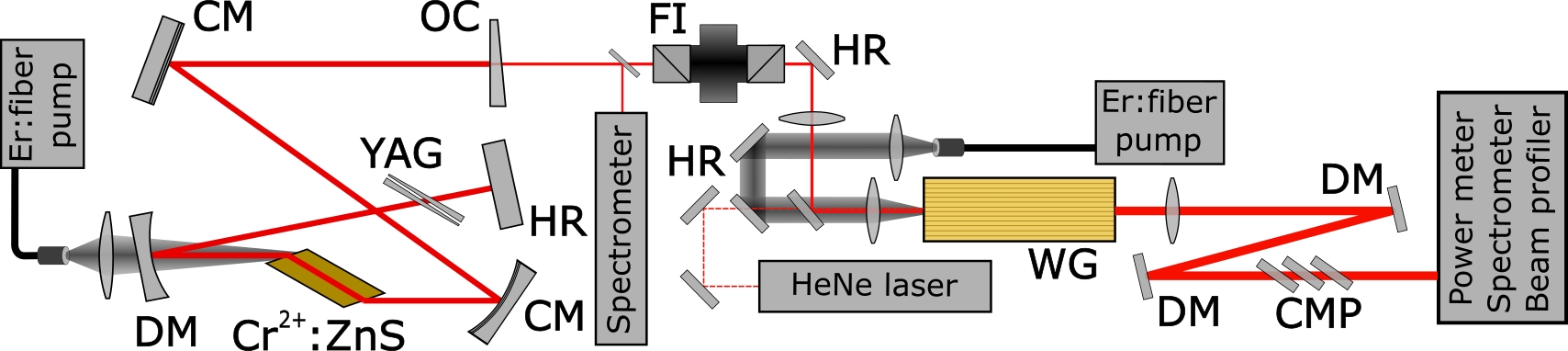}
    \caption{Experimental setup: CM—chirped mirror, OC—output coupler,
    FI—Faraday isolator, YAG—wedges for dispersion adjustment,
    HR—highly reflective mirror, DM—dichroic mirror,
    CMP—Brewster-oriented plates for pulse compression,
    WG—Cr$^{2+}$:ZnS polycrystalline active element with inscribed waveguides; the HeNe laser is used for alignment.}
    \label{fig:setup}
\end{figure*}

\begin{figure}[!t]
    \centering
    \includegraphics[width=0.49\linewidth]{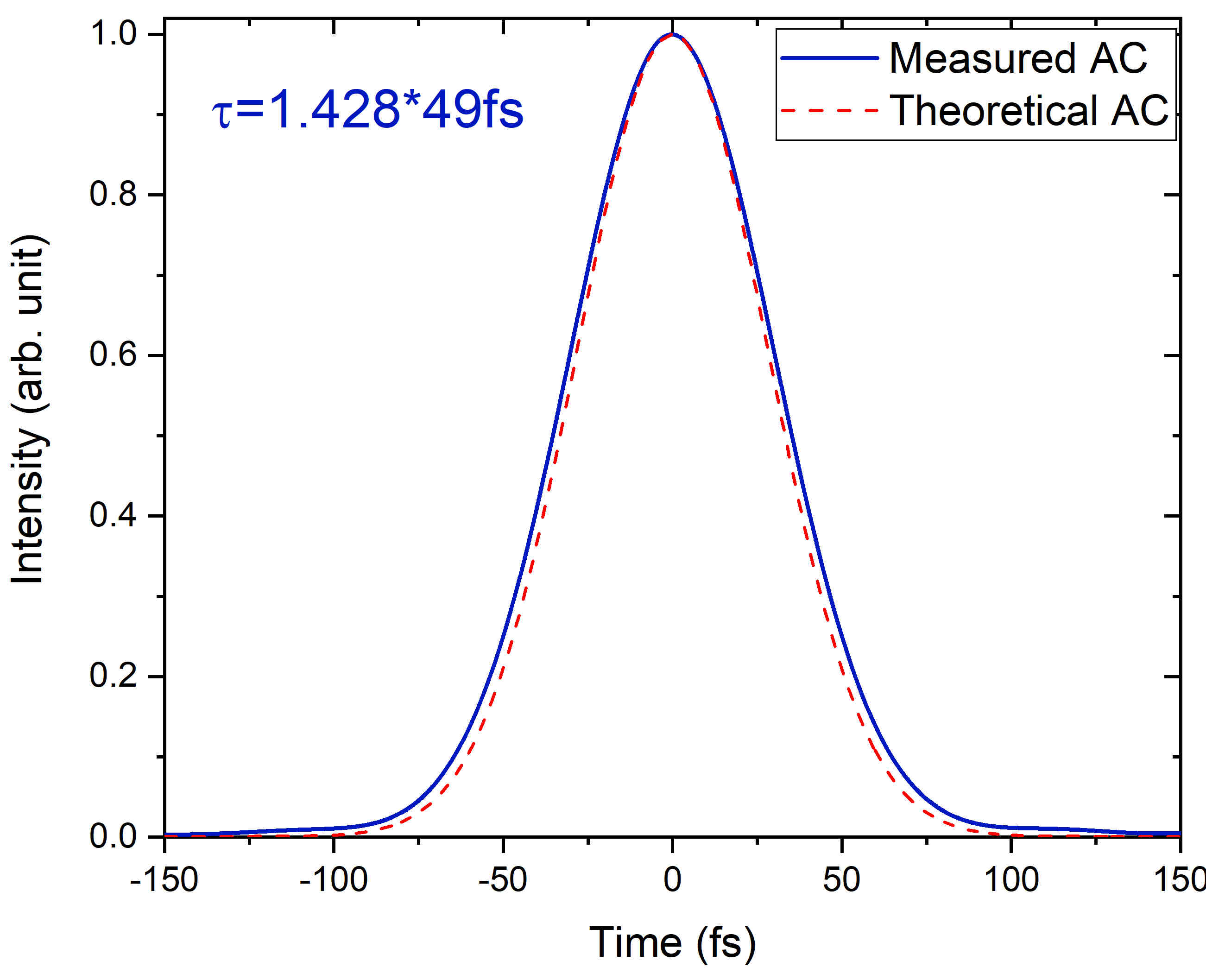}\hfill
    \includegraphics[width=0.49\linewidth]{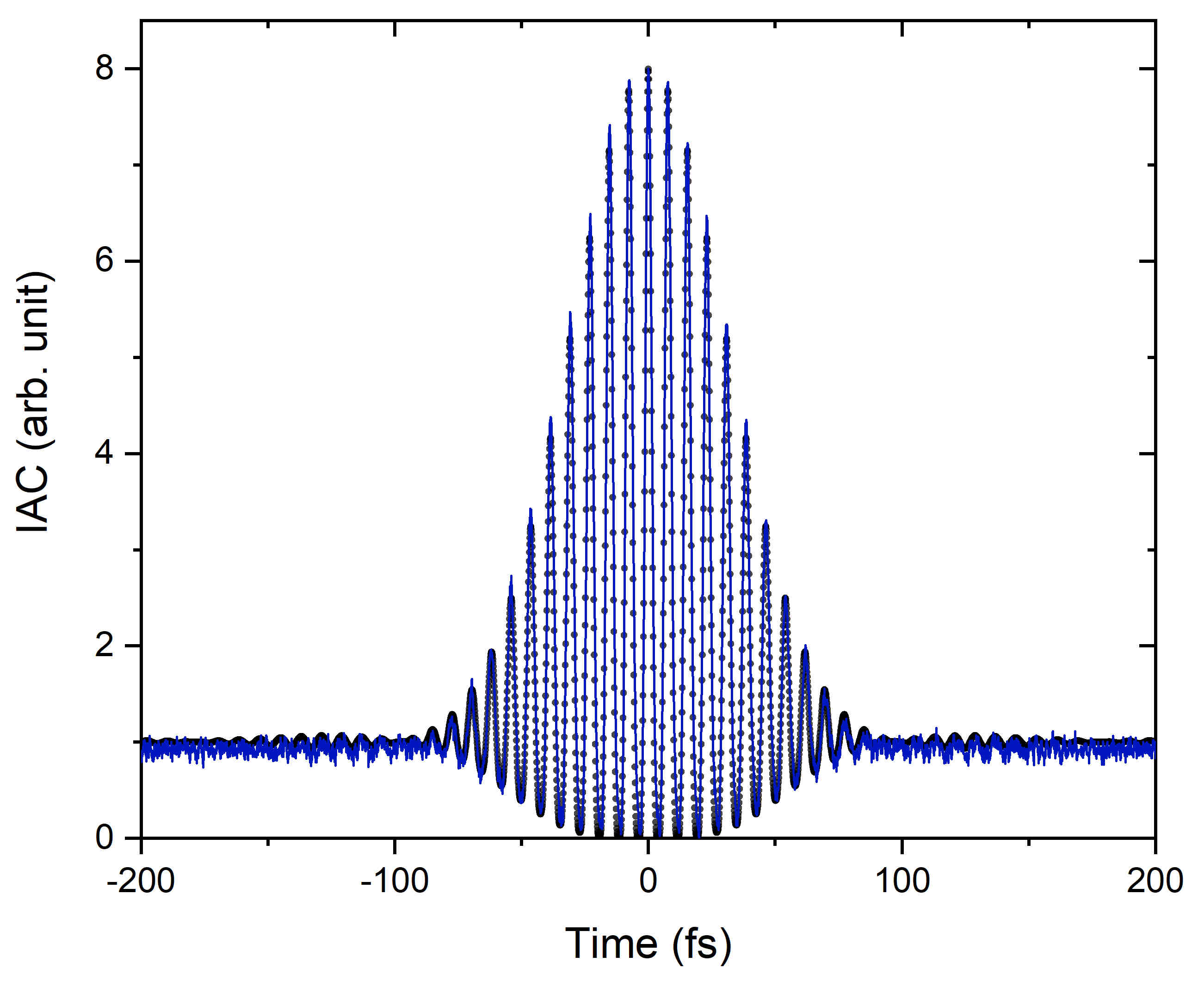}
    \caption{Characterization of the seed pulses. Left: measured intensity autocorrelation and theoretical fit, corresponding to a pulse duration of 49~fs. Right: interferometric autocorrelation.}
    \label{fig:autocorrelation}
\end{figure}

Fig.~\ref{fig:setup} shows the experimental setup. The seed source was a Kerr-lens mode-locked Cr$^{2+}$:ZnS laser similar to the 70-MHz oscillator described in \cite{Rudenkov2023, RudenkovCLEO23, Rudenkov2025}. It was pumped by a low-noise 1610-nm Er:fiber laser through a dichroic mirror (DM); intracavity dispersion was controlled by broadband chirped mirrors (CM) and YAG wedges. The seed spectrum had a FWHM width of 174~nm centered at 2316~nm (Fig.~\ref{fig:ExpSpectra}). The intensity autocorrelation (Fig.~\ref{fig:autocorrelation}, left) yields a pulse duration of 49~fs, and the interferometric autocorrelation (Fig.~\ref{fig:autocorrelation}, right) exhibits the 8:1 peak-to-background ratio without a noticeable pedestal. The corresponding time–bandwidth product of $\approx$0.48 exceeds the transform limit of 0.315 for a sech-squared pulse; the spectral phase at the waveguide entrance is not independently established. A transform-limited sech-squared pulse of the same 49-fs duration would have a bandwidth of about 115~nm at 2316~nm, appreciably narrower than the measured 174~nm. This distinction is important when interpreting the simulated spectral widths. A Faraday isolator (FI) placed after the seed laser protected it from back-reflections from the uncoated facets of the waveguide sample.

\subsection{Spectral broadening in Cr:ZnS waveguide amplifiers}
The experiments focused on the spectral performance of the waveguide amplifiers. The seed, pump, and HeNe alignment beams were focused onto the input facet of the active element (Fig.~\ref{fig:setup}). The average power of the seed pulses incident on the waveguide was approximately 200~mW. The waveguides were pumped by a 25-W Er:fiber laser at 1550~nm (IPG Photonics); a waveplate–polarizer attenuator provided up to 15~W of polarized pump power, focused to a spot of $\approx$18~$\mu$m at the waveguide entrance. The maximum average output power reached $\approx$1.8~W (power-added efficiency $\approx$12.3\%), and the output beam remained nearly diffraction-limited ($M^2<1.2$). After the waveguide, the output passed through dichroic mirrors and a set of Brewster-oriented YAG and sapphire plates (CMP), whose anomalous group-delay dispersion at 2.3~$\mu$m compensates the normal dispersion accumulated in the waveguide and the other optical elements. The output was characterized with an Ophir 30(150)A-BB-18 power meter, an Ocean Optics SD2000 spectrometer (490–1150~nm), an APE waveScan spectrometer (800–2600~nm), and a Thorlabs BP109-IR2 slit-scanning beam profiler (1000–2700~nm).

\begin{figure}[!t]
    \centering
    \includegraphics[width=0.9\linewidth]{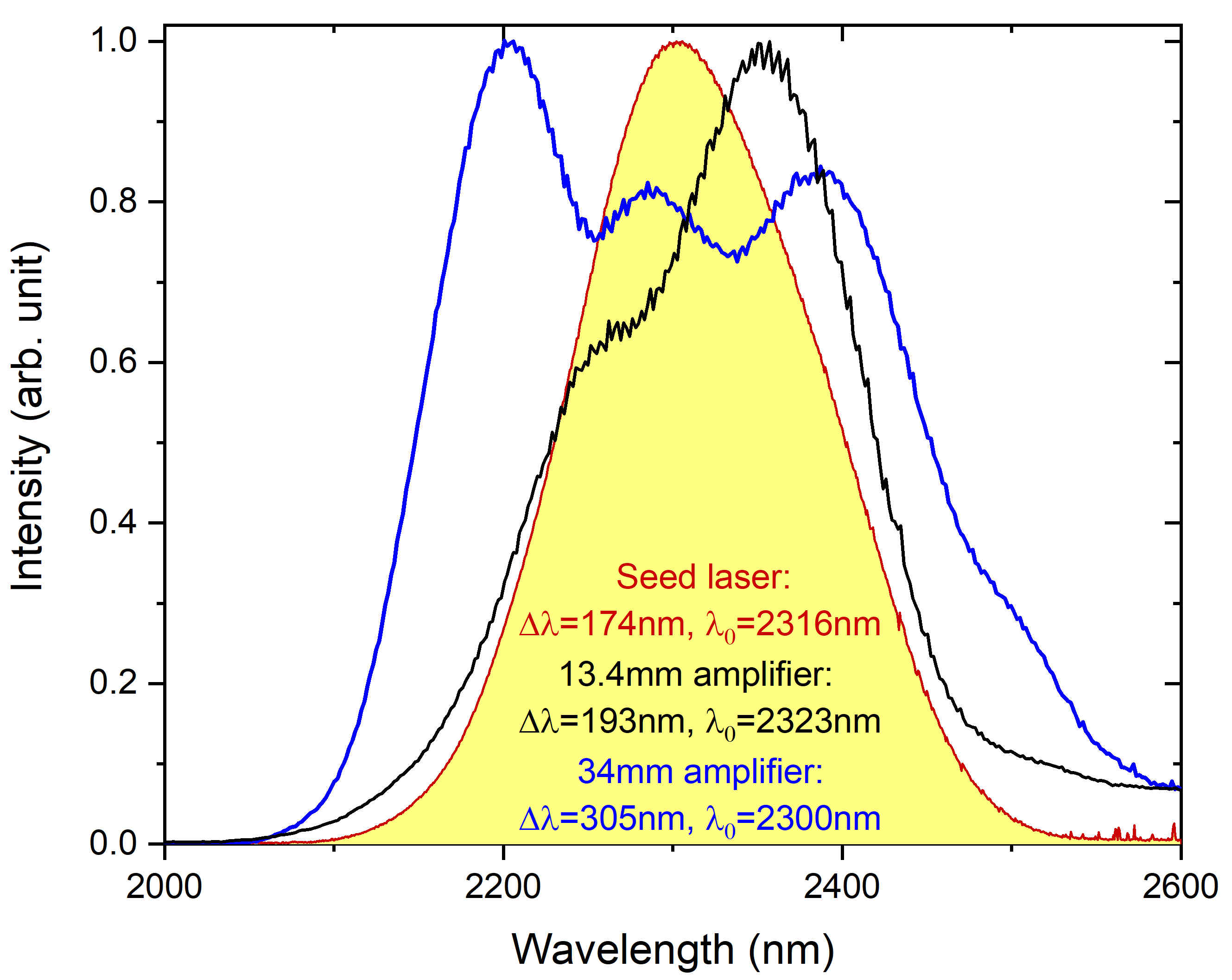}
    \caption{Spectra of the seed laser (filled) and of the output of the 13.4-mm and 34-mm Cr$^{2+}$:ZnS waveguide amplifiers.}
    \label{fig:ExpSpectra}
\end{figure}

Fig.~\ref{fig:ExpSpectra} shows the output spectra of two Cr$^{2+}$:ZnS waveguide amplifiers with interaction lengths of 13.4~mm and 34~mm, together with the seed spectrum. The seed pulses have a spectral bandwidth of \(\Delta\lambda = 174\)~nm centered at \(\lambda_0 = 2316\)~nm. After amplification in the 13.4-mm-long waveguide, the spectrum broadens moderately to \(\Delta\lambda = 193\)~nm, with the central wavelength shifted to \(\lambda_0 = 2323\)~nm. In the 34-mm-long amplifier, the broadening is much more pronounced, reaching \(\Delta\lambda = 305\)~nm at a central wavelength of \(\lambda_0 = 2300\)~nm. The output spectrum of the longer amplifier exhibits three maxima, with the outer ones near 2205 and 2390~nm. In the idealized dispersion-free single-mode SPM picture, the relation $M\approx\phi_{\mathrm{NL}}/\pi+1/2$ \cite{Agrawal} would suggest a nonlinear phase of order $2.5\pi$; in the dispersive, amplifying multimode guide this is only an indicative scale, not a measurement of the accumulated nonlinear phase. It should be noted that the measured spectra extend to approximately 2600~nm, which is the long-wavelength limit of the spectrometer. Because the spectral intensity remains appreciable at this boundary, the spectra of the amplified pulses extend further into the long-wavelength region than can be measured.

\subsection{Multiple-harmonic generation}
\begin{figure*}[!t]
    \centering
    \includegraphics[width=\textwidth]{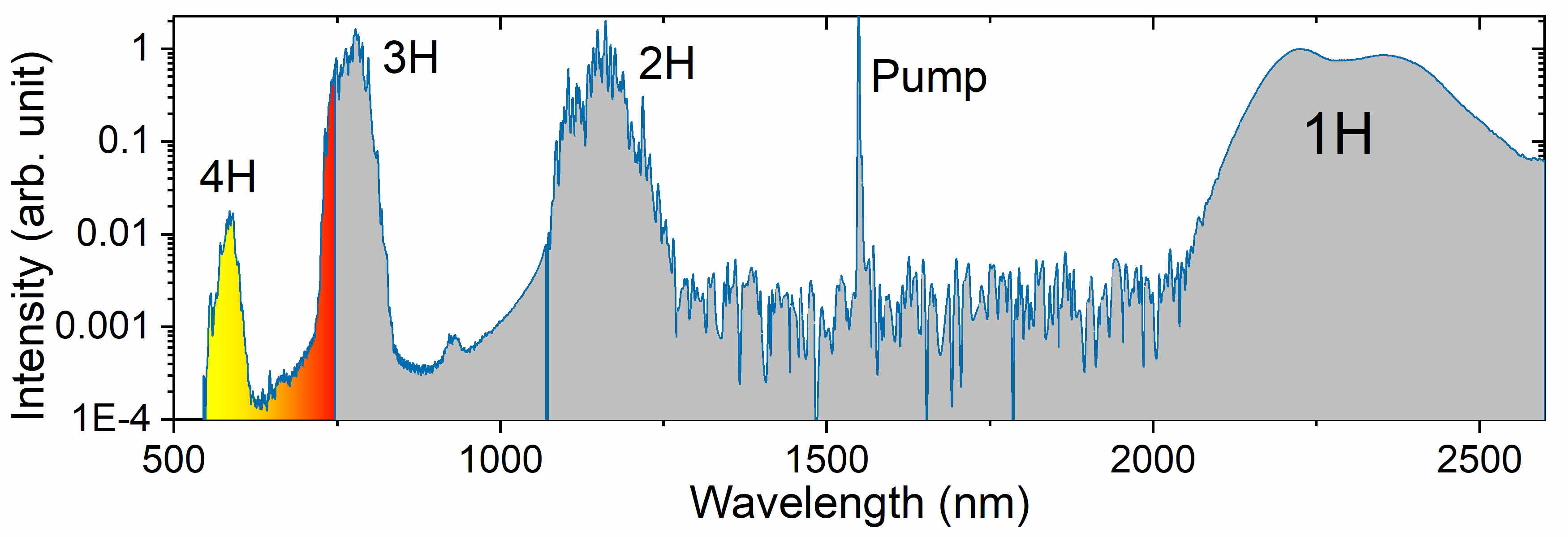}
    \caption{Output spectrum of the 50~$\mu$m Cr$^{2+}$:ZnS polycrystalline waveguide amplifier (logarithmic scale) showing the fundamental (1H), its second (2H), third (3H), and fourth (4H) harmonics, and the residual pump at 1550~nm.}
    \label{fig:4HarmonicsSpectra}
\end{figure*}

Along with the broadening of the fundamental (1H), the waveguide amplifiers generate broadband harmonics (Fig.~\ref{fig:4HarmonicsSpectra}): the second (2H, $\approx$1.16~$\mu$m), third (3H, $\approx$0.78~$\mu$m), and fourth (4H, $\approx$0.59~$\mu$m) harmonics are observed simultaneously, together with the residual 1550-nm pump. The polycrystalline structure of Cr$^{2+}$:ZnS, with randomly oriented crystallites, enables RQPM \cite{BaudrierRaybaut2004}, which can provide broad conversion bandwidth without a periodically poled structure or angular phase-matching adjustment. For second-harmonic generation (SHG) at 2.35~$\mu$m, the coherence length of ZnS, $L_c=\pi/\Delta k\approx29~\mu$m (from the Sellmeier equation \cite{Klein1986}), should be compared with the grain size of the polycrystalline material: RQPM is most efficient when the two are comparable \cite{BaudrierRaybaut2004}. The 3H and 4H can originate from cascaded quadratic processes (sum-frequency mixing of 1H and 2H, and of 2H with itself) and, for the 3H, also from the direct $\chi^{(3)}$ process \cite{Suminas2019}. The large group-velocity mismatch between 1H and 2H in ZnS ($\approx$180~fs/mm at 2.3~$\mu$m) limits the coherent interaction of 50-fs pulses to $\approx$0.3~mm, which broadens the conversion bandwidth, while the fine modulation of the harmonic spectra is consistent with the random superposition of contributions from individual grains. Since the visible/near-IR and IR parts of Fig.~\ref{fig:4HarmonicsSpectra} were recorded with different spectrometers, the relative heights of the harmonic bands do not represent conversion efficiencies. The visible 4H makes the beam path directly observable (Fig.~\ref{fig:ActiveAndPasiveWGs}, top): in the active waveguide, it becomes most pronounced closer to the output end of the active element, consistent with increasing nonlinear emission during amplification. The scattered brightness also depends on conversion, propagation and collection, and is not a calibrated measure of local peak intensity.

\subsection{Cascaded amplification and external nonlinear conversion}
\label{sec:exp_architectures}
\begin{figure*}[!t]
\centering
\includegraphics[width=0.96\textwidth]{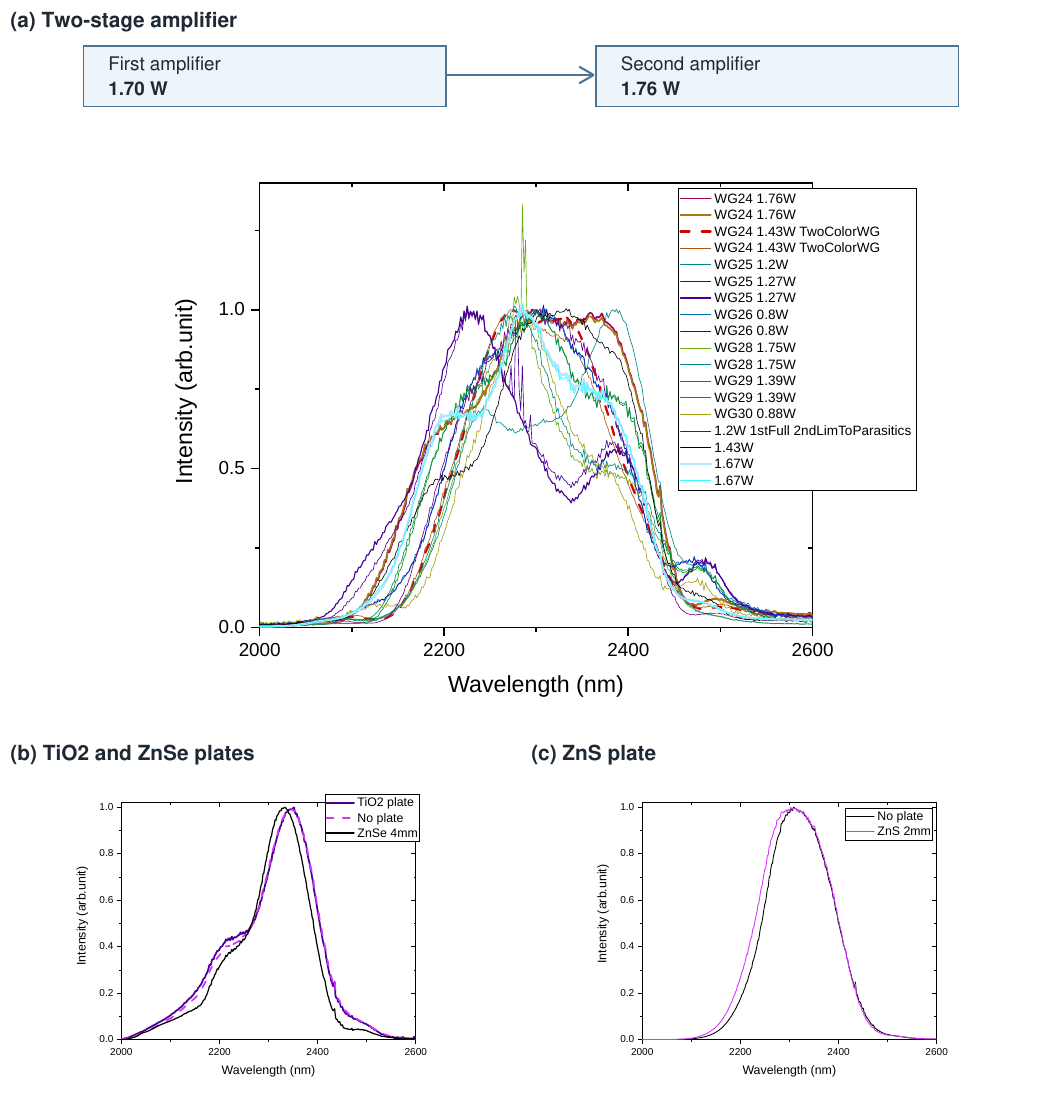}
\caption{Complementary experimental configurations. (a) Reported average powers at the two amplification stages and measured spectra for several waveguide selections and operating conditions. Original waveguide identifiers and trace labels are retained. (b,c) Relative fundamental spectra after the 13.4-mm amplifier with and without additional nonlinear plates. The TiO$_2$ thickness is not specified in the experimental record. Spectra are plotted in arbitrary units and do not compare absolute spectral powers or harmonic conversion efficiencies. Panels use the original experimental plots from the October 2026 laboratory presentation.}
\label{fig:exp_architectures}
\end{figure*}

To assess the scope of the integrated architecture, we also examined cascaded waveguide amplification and the addition of bulk nonlinear plates after amplification (Fig.~\ref{fig:exp_architectures}). In the two-stage arrangement, reported average powers after the first and second amplifiers were 1.70 and 1.76~W, respectively. The measured increase between these two power readings is about 3.5\%, which includes interstage coupling and optical losses and is not an intrinsic gain measurement of the second stage. The experimental record identifies seed stability as a limitation and also notes operation of the second stage limited by parasitic effects. Spectra recorded for different waveguide selections and operating conditions (0.80--1.76~W output) exhibit changes of spectral shape, without substantial spectral intensity at the short-wavelength edge of the displayed 2.0--2.6~$\mu$m window. The records do not establish identical pump powers, interstage transmission or total active lengths across configurations. Thus, these observations motivate a compact single-element architecture but do not establish a general efficiency advantage over cascaded amplifiers.

In a separate comparison, the radiation from the 13.4-mm amplifier was sent through additional TiO$_2$, 4-mm ZnSe or 2-mm ZnS plates. The normalized spectra in Fig.~\ref{fig:exp_architectures}(b,c) show modest changes of the fundamental spectral profile; the ZnSe plate changes the long-wavelength shoulder and the ZnS plate enhances part of the short-wavelength shoulder. The TiO$_2$ and no-plate traces are similar. These comparisons are restricted to the measured fundamental spectral window and do not determine conversion efficiencies, harmonic yields or coherence. The focusing conditions, incident pulse durations and absolute plate transmissions are not established by the available measurements. In contrast, Fig.~\ref{fig:4HarmonicsSpectra} directly establishes simultaneous amplification and the appearance of multiple harmonic bands within the waveguide platform. The complementary experiments illustrate why a separate amplifier followed by an additional nonlinear element is not the only architecture worth pursuing.

\subsection{Passive ZnS waveguide}
In the active Cr$^{2+}$:ZnS waveguides, the spectrum of the amplified pulses showed little tendency to broaden toward wavelengths below approximately 2~\(\mu\)m. A possible explanation is the strong absorption of Cr$^{2+}$ ions in the 1.5–2~\(\mu\)m spectral region, which may suppress short-wavelength components generated by nonlinear spectral broadening. This is a limitation of the doped guide rather than of ZnS in general. To examine this hypothesis, we performed an additional experiment in which the radiation from the active waveguide amplifier was coupled into a passive waveguide containing no Cr$^{2+}$ ions. For this purpose, depressed-cladding waveguides with diameters of 20, 30, 40, and 50~$\mu$m were written in a 50-mm-long polycrystalline ZnS sample; the best performance was obtained with the 50-$\mu$m waveguides.

In this experiment, imperfect coupling and distributed losses can both reduce the nonlinear interaction. In the active waveguide, imperfect coupling can be partially compensated by optical gain, whereas no such compensation occurs in the passive guide. For a recorded incident power of 1.4~W, the four input-focusing settings denoted f20, f30, f40 and f50 yielded 124, 154, 142 and 133~mW, respectively, corresponding to total transmissions of 8.9, 11.0, 10.1 and 9.5\% [Fig.~\ref{fig:exp_passive_char}(b)]. The best setting increases the transmitted power by about 24\% relative to f20. The labels are retained as experimental setting identifiers; their precise focal lengths and units are not specified in the record. The measured 11\% is an external power ratio, not an internal propagation efficiency. The passive-setup record indicates a Brewster-oriented input arrangement, but does not specify the facet incidence and polarization sufficiently to assign a numerical Fresnel loss to each facet. The measured total transmission therefore cannot separate input coupling, facet losses and distributed attenuation. The model below uses nominal facet transmissions as a sensitivity-analysis assumption, not a determination of the experimental loss budget.

\begin{figure}[!t]
    \centering
    \includegraphics[width=1\linewidth]{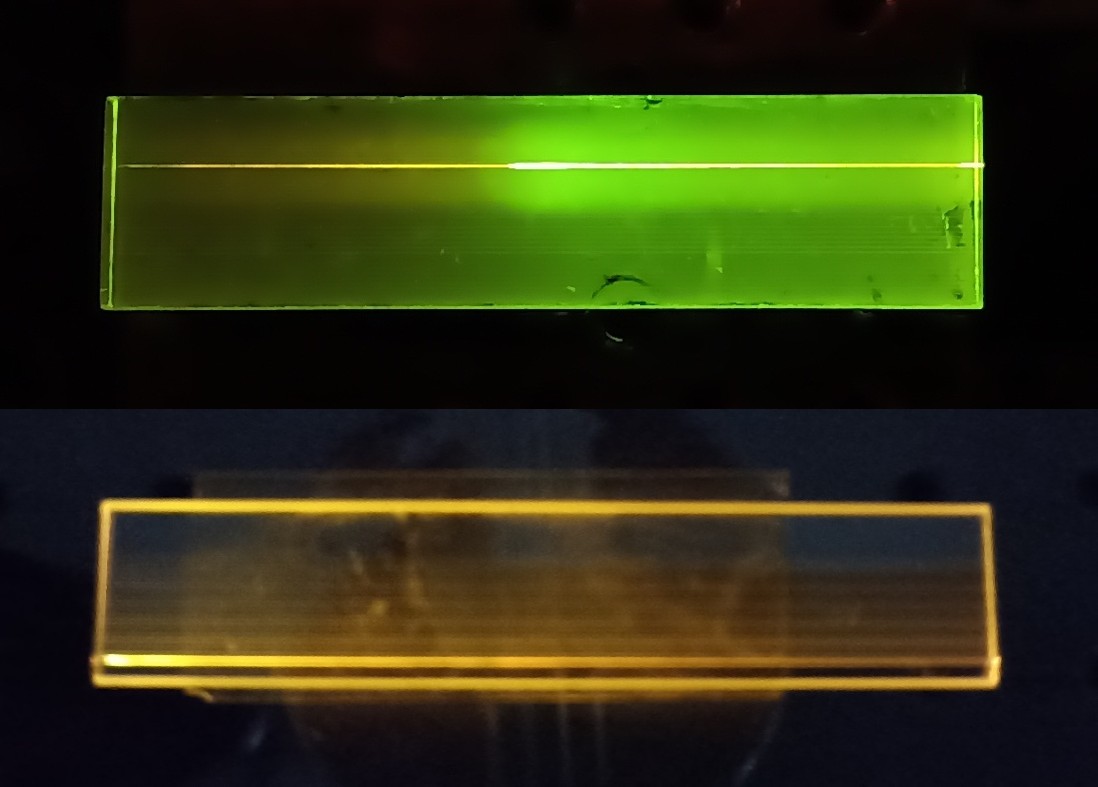}
    \caption{Photographs of the visible fourth-harmonic scattering along the active Cr$^{2+}$:ZnS (top) and passive ZnS (bottom) waveguides (propagation from left to right).}
    \label{fig:ActiveAndPasiveWGs}
\end{figure}

Fig.~\ref{fig:ActiveAndPasiveWGs} compares the visible fourth-harmonic scattering in the active and passive waveguides. In contrast to the active waveguide, the strongest fourth-harmonic scattering in the passive waveguide is observed near the input, after which its intensity gradually decreases along the propagation direction. The observed decrease is consistent with a reduction of the pulse peak power by dispersive stretching and propagation losses, although scattering and collection also influence the recorded brightness: at 2.35~$\mu$m, ZnS has a group-velocity dispersion (GVD) $\beta_2\approx123$~fs$^2$/mm (Sec.~\ref{sec:model}), so that the dispersion length $L_D=T_0^2/\beta_2$ of a 50-fs pulse ($T_0=\tau_{\mathrm{FWHM}}/1.763$) is only $\approx$6~mm.

\begin{figure}[!t]
    \centering
    \includegraphics[width=0.9\linewidth]{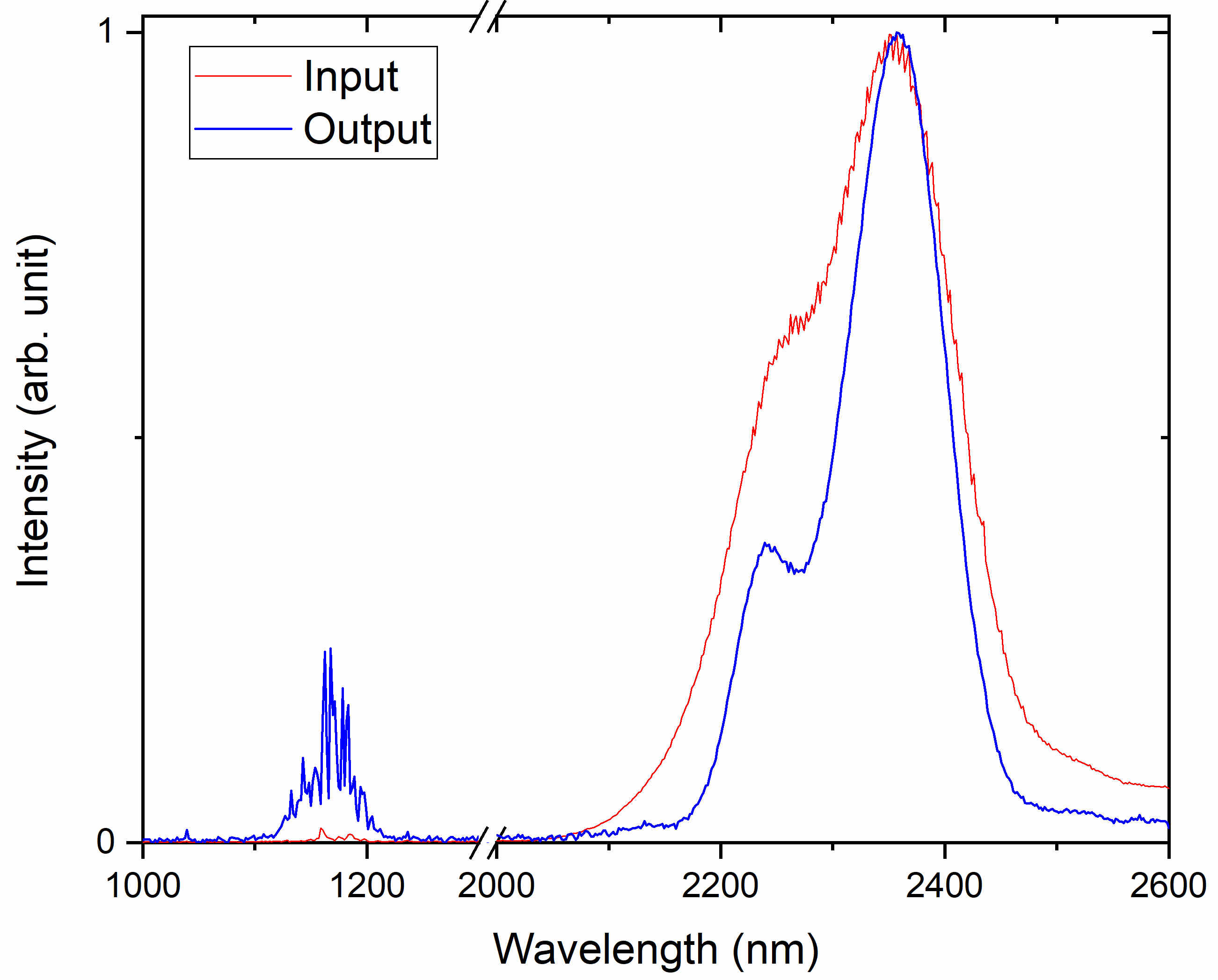}
    \caption{Normalized input (red) and output (blue) spectra of the passive ZnS waveguide.}
    \label{fig:PassiveWGInputOutputSpectra}
\end{figure}

Fig.~\ref{fig:PassiveWGInputOutputSpectra} shows the input and output spectra of the passive waveguide. At the output, a pronounced, spectrally modulated second-harmonic band around 1.13–1.21~$\mu$m appears, whereas it is barely visible in the input spectrum. At the same time, the output fundamental spectrum becomes narrower on its short-wavelength side (2.15–2.3~$\mu$m) and shows no additional broadening. The recorded output profile for the 50-$\mu$m guide is comparatively compact, although multimode content is expected and the beam image alone does not determine modal populations or spatial coherence. This indicates that nonlinear frequency conversion continues in the passive ZnS waveguide, while fundamental spectral broadening remains limited. A low guided peak power and temporal stretching are plausible limitations. The expected benefit of a Cr-free waveguide, namely spectral broadening below 2~$\mu$m, therefore requires efficient coupling; the simulations below quantify what can be expected under such conditions.

\subsection{Transverse characterization of the inscribed structures}
\label{sec:exp_index}
\begin{figure*}[!t]
\centering
\includegraphics[width=0.96\textwidth]{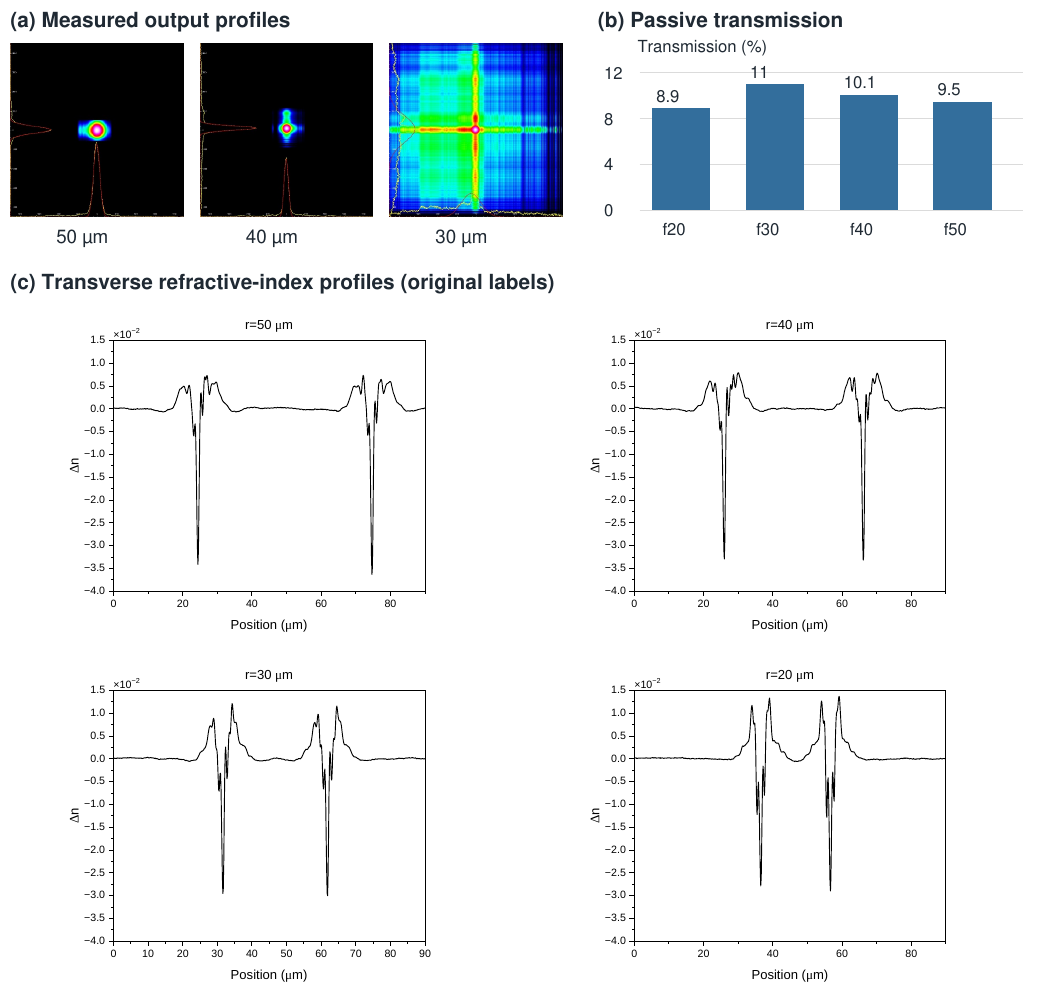}
\caption{Experimental characterization of passive ZnS structures. (a) Recorded transverse output beam profiles for nominal 50-, 40- and 30-$\mu$m waveguides (original camera displays; not common-scale intensity maps). (b) External transmission at 1.4~W incident power for the four recorded focusing settings. (c) Measured transverse refractive-index modifications of test structures; original $r$ labels are retained without interpreting them as radii or diameters. The index minima represent local track modifications, not the equivalent step-index contrast of the modeled guide. Data and original graphical objects are from the October 2026 laboratory presentation.}
\label{fig:exp_passive_char}
\end{figure*}

Figure~\ref{fig:exp_passive_char}(a) compares recorded beam-profile images for the nominal 50-, 40- and 30-$\mu$m guides. The 50-$\mu$m image shows a compact central feature; the smaller structures exhibit more pronounced spatial features or background. As the images are not accompanied by a common quantitative intensity calibration or a modal decomposition, they provide qualitative evidence of the dependence on the guide and launch conditions, not quantitative evidence of single-mode operation. Together with the transmission measurements, they motivate a comparison of different initial modal populations at fixed guided energy.

Transverse refractive-index profiles measured on the inscribed test structures [Fig.~\ref{fig:exp_passive_char}(c)] show narrow negative index modifications separated by a region close to the background index, with positive-index shoulders adjacent to the modified tracks. The local depressions are of order $-3\times10^{-2}$ (approximately $-0.028$ to $-0.037$ read from the plotted profiles). These are graphical estimates of local modifications, not fitted effective cladding contrasts. The original labels $r=20$, 30, 40 and 50~$\mu$m are retained as sample identifiers; their relation to the nominal guide diameters has not been established. The measurement geometry and wavelength are not specified in the presentation. The profiles illustrate the spatially nonuniform confinement of the fabricated structures and motivate the use of an effective index contrast in the model. A full measured transverse index map would be needed to reconstruct the modal spectrum of an individual device and account for azimuthally dependent modes or leakage through the discrete cladding tracks.

\section{Multimode propagation model}
\label{sec:model}
\subsection{Step-index eigenmodes and dispersion}
The depressed-cladding waveguide is represented by an equivalent circular step-index guide of radius $a=D/2$, with $n_{\rm core}=n(\lambda)$ and $n_{\rm clad}=n(\lambda)-\Delta n$. The contrast is an effective parameter, not a measured reconstruction of the inscribed tracks. The measured profiles in Fig.~\ref{fig:exp_passive_char}(c) exhibit localized index depressions and adjacent positive modifications rather than a uniform cladding. The modeled contrasts of 0.003 and 0.02 therefore represent two selected effective-confinement scenarios; the local measured track depression of order 0.03 does not calibrate either value. No unique mapping from these one-dimensional profiles to the circular step-index model is assumed. We use the cubic-ZnS Sellmeier parametrization \cite{Klein1986} employed in the numerical solver,
\begin{equation}
n^2=8.393+\frac{0.14383}{\lambda^2-0.2421^2}
+\frac{4430.99}{\lambda^2-36.71^2},
\label{eq:sellmeier}
\end{equation}
where $\lambda$ is in $\mu$m. Within the scalar weak-guidance approximation we consider the radially symmetric $\mathrm{LP}_{0m}$ family. A mode at angular frequency $\omega$ has the field
\begin{equation}
F_m(r)=C_m\begin{cases}
J_0(u_m r/a), & r\leq a,\\
J_0(u_m)K_0(w_m r/a)/K_0(w_m), & r>a,
\end{cases}
\label{eq:radialmode}
\end{equation}
with $2\pi\int_0^\infty |F_m|^2r\,dr=1$. Here $J_l$ and $K_l$ are Bessel and modified Bessel functions. The transverse parameters obey
\begin{align}
u_m^2&=a^2(k^2n_{\rm core}^2-\beta_m^2),\\
w_m^2&=a^2(\beta_m^2-k^2n_{\rm clad}^2),\\
V^2&=u_m^2+w_m^2=a^2k^2(n_{\rm core}^2-n_{\rm clad}^2),
\end{align}
where $k=\omega/c$. Continuity at the interface yields \cite{SnyderLove}
\begin{equation}
u_m\frac{J_1(u_m)}{J_0(u_m)}=w_m\frac{K_1(w_m)}{K_0(w_m)}.
\label{eq:characteristic}
\end{equation}
The higher radial orders have cutoff values of $V$ given by successive positive zeros of $J_1$; the fundamental has no finite-$V$ cutoff. For the fundamental-only calculations, the roots are calculated over the frequency interval corresponding to 0.9--4~$\mu$m; the separate four-band model uses a 0.405--4~$\mu$m material-dispersion window (Sec.~\ref{sec:harmonic_model}). For each retained carrier-guided mode we interpolate the propagation constant only on its numerically resolved guided branch. Components outside this branch are rejected. The model does not include azimuthally dependent modes, polarization coupling, or modes guided only at newly generated frequencies but not at the carrier.

The group delay and group-velocity dispersion (GVD) per unit length are
\begin{equation}
\beta_{1,m}=\frac{\partial\beta_m}{\partial\omega},\qquad
\beta_{2,m}=\frac{\partial^2\beta_m}{\partial\omega^2}.
\end{equation}
The group-delay dispersion (GDD) is $\beta_{2,m}L$; relative intermodal delay is $L(\beta_{1,m}-\beta_{1,1})$. Rather than truncating the Taylor expansion, the propagation algorithm retains the full calculated $\beta_m(\omega)$.

\subsection{Nonlinear propagation: phase modulation and coherent FWM}
Let $A_m(z,\tau)$ be the slowly varying envelope normalized so that $|A_m|^2$ is modal power, and $\tau=t-\beta_{1,1}z$ a common retarded time. The carrier convention is $\exp[i\beta_m(\omega_0)z-i\omega_0 t]$ and the Fourier transform is
\begin{equation}
W_m(z,f)=\int A_m(z,\tau)e^{i2\pi(f-f_0)\tau}\,d\tau,
\end{equation}
with $\omega=2\pi f$. Both fundamental-band models obey
\begin{equation}
\frac{\partial A_m}{\partial z}=\mathcal F^{-1}\{\mathcal L_mW_m\}+\mathcal N_m[A],
\label{eq:mmnlse}
\end{equation}
\begin{align}
\mathcal L_m(\omega)&=i\mathcal D_m(\omega)+\tfrac12[g(\lambda)-\alpha(\lambda)],\\
\mathcal D_m(\omega)&=\beta_m(\omega)-\beta_m(\omega_0)\nonumber\\
&\quad-\beta_{1,1}(\omega-\omega_0).
\end{align}
The gain $g$ and attenuation $\alpha$ are power coefficients in m$^{-1}$. The reference phase-modulation approximation retains SPM and XPM:
\begin{equation}
\mathcal N_m^{\rm PM}=iA_m\sum_n G_{mn}|A_n|^2,
\label{eq:phase_only}
\end{equation}
\begin{equation}
G_{mn}=(2-\delta_{mn})\frac{n_2\omega_0}{c}\int |F_m|^2|F_n|^2\,dA.
\label{eq:overlap}
\end{equation}
The diagonal elements describe SPM, the off-diagonal elements XPM, including the scalar co-polarized factor of two. Defining $A_{{\rm eff},m}^{-1}=\int |F_m|^4dA$ gives $G_{mm}=n_2\omega_0/(c A_{{\rm eff},m})$. We adopt $n_2=5\times10^{-19}$~m$^2$/W, an assumed effective Kerr coefficient \cite{Adair1989}, not a measurement at the experimental carrier.

The complete coherent scalar cubic interaction within the retained radial basis is \cite{Poletti2008,Wright2015,Perret2019}
\begin{align}
\mathcal N_m^{\rm FWM}&=i\sum_{n,p,q}\Gamma_{mnpq} A_n A_p A_q^*\nonumber\\
&\qquad\times e^{i\Delta\beta_{mnpq}z},\label{eq:full_fwm}\\
\Gamma_{mnpq}&=\frac{n_2\omega_0}{c}\int F_m^*F_nF_pF_q^*\,dA,\label{eq:quartic}\\
\Delta\beta_{mnpq}&=\beta_n(\omega_0)+\beta_p(\omega_0)\nonumber\\
&\quad-\beta_q(\omega_0)-\beta_m(\omega_0).
\end{align}
The signed carrier-frequency transverse profiles enter the quartic tensor, including radial nodes. The full sum includes the SPM terms $n=p=q=m$ and the two permutations yielding XPM for each $n\ne m$. Equation~\eqref{eq:full_fwm} therefore replaces Eq.~\eqref{eq:phase_only}; it is not added to it. Additional terms allow phase-sensitive energy exchange and nonlinear excitation of initially empty radial modes. The carrier mismatch in Eq.~\eqref{eq:full_fwm} is supplemented by the full spectral dispersion through $\mathcal D_m(\omega)$, so detuning-dependent phase mismatch and temporal walk-off are retained.

In the conservative phase-modulation approximation every modal energy $E_m=\int|A_m|^2d\tau$ is separately conserved during the nonlinear step. For the full interaction, let $U=\sum_m F_m A_m e^{i\beta_m(\omega_0)z}$. Projection of $i(n_2\omega_0/c)|U|^2U$ onto the orthonormal basis gives Eq.~\eqref{eq:full_fwm}; hence
\begin{equation}
\left.\frac{d}{dz}\sum_m E_m\right|_{\rm Kerr}
=2\operatorname{Re}\left[i\frac{n_2\omega_0}{c}\int |U|^4\,dA\,d\tau\right]=0.
\label{eq:kerr_conservation}
\end{equation}
The individual $E_m$ need not be invariant. This distinction permits a direct test of whether spatial energy redistribution enhances or suppresses spectral extension. The model is scalar, instantaneous and restricted to the fundamental band and retained radial modes. Frequency-dependent $n_2$ and nonlinear overlaps, self-steepening, Raman response, nonlinear absorption, linear random mode coupling, azimuthal modes and polarization coupling are omitted.

\subsection{Launch, gain, and absorption}
The incident spatial field is a normalized centered Gaussian $U(r)\propto\exp(-r^2/w_0^2)$, with $w_0=10~\mu$m (assumed $1/e^2$ intensity radius). Its projections are $c_m=\int F_m^*U\,dA$. The initial modal envelopes before spectral trimming have the form
\begin{equation}
A_m(0,\tau)=\frac{c_m}{\sqrt{\sum_n|c_n|^2}}
\sqrt{\frac{\eta E_{\rm inc}}{2T_0}}\,\mathrm{sech}(\tau/T_0),
\end{equation}
where $T_0=\tau_{\rm FWHM}/1.763$ and $\eta$ is the total fraction launched into the retained guided modes. When specified, a spectral phase $\Phi_2(\omega-\omega_0)^2/2$ is imposed. In the reference calculations $\eta=1$ defines the energy already guided; in the amplifier model $\eta=T_{\rm in}\sum_m|c_m|^2$ (capped at $T_{\rm in}$), with $T_{\rm in}=T_{\rm out}=0.85$ the approximate facet power transmissions. In the passive sensitivity cases $\eta$ is prescribed independently of the normalized modal fractions. The reference temporal input is a transform-limited sech pulse (49~fs in the active calculations), not a reconstruction of the measured seed. Its frequency FWHM is approximately $0.315/49~\mathrm{fs}$ (6.43~THz), corresponding to about 115~nm near 2.316~$\mu$m. The measured 174-nm spectrum and its unknown spectral phase are not imposed. An improved input would use the measured wavelength density converted to frequency density via $S_f=S_\lambda\lambda^2/c$ and a spectral phase constrained by the temporal measurement. The bandwidth and intensity autocorrelation alone do not determine the sign of a quadratic spectral phase; both signs should therefore be tested rather than fitted independently to the output.

The effective active-guide gain and absorption are represented by
\begin{align}
g(\lambda)&=g_0\exp[-4\ln2((\lambda-\lambda_g)/B_g)^2],\\
\alpha(\lambda)&=\alpha_{\rm bg}+\alpha_0\exp[-4\ln2((\lambda-\lambda_a)/B_a)^2],
\end{align}
with $\lambda_g=2.35~\mu$m, $B_g=0.40~\mu$m, $\lambda_a=1.75~\mu$m and $B_a=0.35~\mu$m. These phenomenological profiles are not measured cross sections. Peak absorption values 0, 5 and 20~dB/cm are used for sensitivity analysis (1~dB/cm corresponds to $10\ln10$~m$^{-1}$). A carrier-level estimate of the 34-mm zero-absorption gain is obtained from
\begin{equation}
g(\lambda_0)-\alpha(\lambda_0)=\frac{1}{L}\ln\frac{E_{\rm target}}{T_{\rm out}\eta E_{\rm inc}}.
\end{equation}
Here $E_{\rm target}=1.8~\mathrm{W}/70~\mathrm{MHz}=25.7$~nJ and $E_{\rm inc}=3$~nJ. For each geometry the estimated gain is kept fixed when changing length (13.4 or 34~mm) and absorption, rather than refitting each spectrum. Gain narrowing and temporal stretching mean that the carrier-level estimate need not reproduce the target integrated energy. Gain saturation, pump depletion, spatially varying inversion and amplified spontaneous emission are omitted.

For the passive 50-mm waveguide we impose the best measured external transmission in Fig.~\ref{fig:exp_passive_char}(b) as a constraint on the simplified model,
\begin{equation}
T_{\rm tot}=\eta T_{\rm out}e^{-\alpha_{\rm bg}L}=0.11.
\label{eq:transmission}
\end{equation}
Here the nominal $T_{\rm out}=0.85$ is a model assumption and $\eta$ includes the assumed input-facet and launch losses. The recorded Brewster-oriented input arrangement does not fix the individual facet transmissions. We compare two illustrative loss allocations consistent with the total transmission under this assumption: $\eta=0.11/0.85$ and $\alpha_{\rm bg}=0$, or $\eta=0.50$ and $\alpha_{\rm bg}=\ln(0.50\times0.85/0.11)/L$ (about 1.17~dB/cm). For comparability with the amplifier-output target, the modeled incident passive pulse has 25.7~nJ and an assumed 100-fs duration. This is a sensitivity case at 1.8~W and 70~MHz, rather than a reconstruction of the 1.4-W transmission measurement (20~nJ at 70~MHz). Two prospective 14-mm guides use $\eta=0.70$, zero background loss, and input GDD of either 0 or $-1000$~fs$^2$.

\subsection{Numerical method and spectral metrics}
We integrate Eq.~\eqref{eq:mmnlse} by symmetric split-step propagation, applying half-steps of $\exp(\mathcal L_m h/2)$ on either side of the nonlinear step of length $h$. For Eq.~\eqref{eq:phase_only} the update is exact:
\begin{equation}
A_m\longmapsto A_m\exp\big[ih\sum_n G_{mn}|A_n|^2\big].
\end{equation}
For Eq.~\eqref{eq:full_fwm} we use implicit midpoint integration with step-averaged carrier-phase factors,
\begin{align}
\mathcal P(z,h;\Delta\beta)&=\frac1h\int_z^{z+h}e^{i\Delta\beta z'}\,dz'\nonumber\\
&=e^{i\Delta\beta(z+h/2)}\frac{\sin(\Delta\beta h/2)}{\Delta\beta h/2}.
\label{eq:phaseaverage}
\end{align}
The last ratio is unity at zero mismatch. The implicit update is $A^+=A^-+h\overline{\mathcal N}^{\rm FWM}[(A^-+A^+)/2]$, where the overbar denotes replacement of the carrier phase by Eq.~\eqref{eq:phaseaverage}. The averaging is exact for frozen envelopes but approximate for evolving fields. The solver subdivides the nonlinear step if the midpoint iteration fails to meet the residual tolerance. A comparison algorithm resolves the carrier phases by limiting the longitudinal step to $h\max|\Delta\beta|\leq0.25$ and using the instantaneous midpoint phase.

The study grid contains 16384 temporal points with spacing 1~fs, maximum longitudinal step 25~$\mu$m and 1401 dispersion samples (plus the carrier if needed). Spectral components outside retained guided branches are rejected. For each mode the cumulative energy balance is
\begin{equation}
E_m(z)-E_m(0)=K_m(z)+L_m(z)-R_m(z),
\label{eq:modal_balance}
\end{equation}
where $K_m$ records the change in nonlinear steps, $L_m$ the change in linear steps and $R_m$ the rejected spectral energy. In particular, $\sum_m K_m=0$ tests Eq.~\eqref{eq:kerr_conservation}. Across the 48 supplied full-FWM deterministic runs, the largest relative total energy-balance residual is $8.1\times10^{-11}$. Conservation does not by itself establish phase or spectral convergence.

For the prospective 14-mm passive guide A, reduction of the maximum step from 25 to 12.5 and 6.25~$\mu$m changes the energy below 2~$\mu$m from 15.026 to 15.062 and 15.072~pJ, respectively (0.31\% across the range), with no change in the sampled spectral edges. The net Kerr transfer to LP$_{01}$ changes by less than 0.08\%. A further 4-mm case-A benchmark, reported as phase-resolved in the calculation protocol, differs from the phase-averaged run by 0.5\% in blue energy and 0.17\% in LP$_{01}$ Kerr transfer. The archived CSVs do not independently record the integrator setting for this benchmark. These tests support the longitudinal discretization for A; equivalent validation for the larger modal basis and temporal-grid refinement remain outstanding.

For full spatial collection in the orthogonal-mode approximation the spectral energy density is $S_f=\sum_m|W_m|^2$ (J/Hz), with $E=\int S_f\,df$ and $S_\lambda=(c/\lambda^2)S_f$ (J/m when $\lambda$ is in m). Spectral widths are outermost crossings or sampled edges of the indicated relative intensity threshold on $S_\lambda$; an outer interval can contain spectral minima. In particular,
\begin{equation}
Q_b=\frac{\int_{\lambda<2\,\mu{\rm m}} S_\lambda\,d\lambda}{\int S_\lambda\,d\lambda},\qquad E_b=EQ_b.
\label{eq:blue}
\end{equation}
The integrals are evaluated on the simulated frequency grid. The short-wavelength energy includes any seed tails and added noise already present at the input; it is not a net conversion efficiency. In an amplifier $Q_b$ may decrease while $E_b$ increases because gain preferentially amplifies the central spectrum. A spectrometer with wavelength-dependent throughput and finite spatial acceptance need not measure the ideal spatially integrated spectrum.

\subsection{Coupled harmonic bands and random quasi-phase matching}
\label{sec:harmonic_model}
The fundamental-band models deliberately exclude harmonic conversion to isolate the Kerr-driven spectral limitations. To examine the independently observed harmonic bands (Fig.~\ref{fig:4HarmonicsSpectra}), we use a separate four-band model with quadratic and cubic nonlinearities. It retains scalar radial modes $F_a(r)$ with the composite index $a=(j,m)$, harmonic order $j_a=j=1,\ldots,4$ and carrier frequency $j_a\omega_0$. Each mode has its own carrier propagation constant $\beta_a$, full spectral dispersion and cutoff mask, all in the common retarded frame of the fundamental LP$_{01}$ mode. The carrier-normalized electric-field profile is
\begin{equation}
G_a(r)=\sqrt{\frac{2j_a}{\epsilon_0 c n_j}}F_a(r),\qquad A_a=\sqrt{j_a}u_a,
\end{equation}
where $n_j=n(\lambda_0/j)$ is the core refractive index. The envelopes $A_a$ are power-normalized, $E_a=\int |A_a|^2d\tau$. The auxiliary envelopes $u_a$ provide a convenient common normalization for reciprocal frequency conversion. The scalar evolution is
\begin{equation}
\partial_z u_a=\hat{\mathcal L}_a u_a+i\frac{\partial \mathcal H}{\partial u_a^*},
\label{eq:harm_evolution}
\end{equation}
where $\mathcal H$ is a real nonlinear interaction generator local in retarded time. Define $v_a=u_a\exp(i\beta_a z)$ and the signed overlap $I_{a\cdots b}=\int G_a\cdots G_b\,dS$ (the radial profiles are real). With ordered indices, the implemented generator is
\begin{align}
\mathcal H_2&=C_2(z)\!\!\sum_{j_a+j_b=j_d}\!\! I_{abd}v_av_bv_d^*+\mathrm{c.c.},\\
\mathcal H_{3,22}&=\tfrac32 C_3\!\!\sum_{j_a+j_b=j_c+j_d}\!\! I_{abcd}v_av_bv_c^*v_d^*,\\
\mathcal H_{3,31}&=C_3\!\!\sum_{j_a+j_b+j_c=j_d}\!\! I_{abcd}v_av_bv_cv_d^*+\mathrm{c.c.},\\
\mathcal H&=\mathcal H_2+\mathcal H_{3,22}+\mathcal H_{3,31},
\end{align}
with
\begin{equation}
C_2(z)=\frac{\epsilon_0\omega_0 d(z)}4,\quad C_3=\frac{\epsilon_0\omega_0\chi^{(3)}}{16},\quad
\chi^{(3)}=\frac{4\epsilon_0 c n_1^2n_2}{3}.
\end{equation}
Here $n_2$ in the last expression is the nonlinear index, not the core index at 2H. The pair--pair sum is real because the conjugate terms occur in the same sum; no further conjugate is added. Differentiation yields the forward and reciprocal terms, including the two permutations of XPM, intraband and interband FWM, the quadratic channels $1+1\leftrightarrow2$, $1+2\leftrightarrow3$, $1+3\leftrightarrow4$, $2+2\leftrightarrow4$, and cubic $1+1+1\leftrightarrow3$ and $1+1+2\leftrightarrow4$. The phase of each interaction is determined by the corresponding signed sum of carrier propagation constants. For a single fundamental mode the cubic phase coefficient reduces to $n_2\omega_0/(cA_{\rm eff})$. The sums describe carrier-resonant processes within the retained envelope bands, not a broadband vector Maxwell model.

In a polycrystalline medium the effective quadratic response depends on crystallite orientation \cite{BaudrierRaybaut2004,Suminas2019,Lemoine2026}. We use the exploratory scalar approximation $d(z)=d_{\rm rms}s_k$ on grain $k$, with independent signs $s_k=\pm1$ and lognormally distributed longitudinal grain lengths (mean 30~$\mu$m, relative standard deviation 0.5). The reference realization contains 1123 grains (mean 30.28~$\mu$m); $d_{\rm rms}=5$, 10 and 20~pm/V are assumed effective coefficients used for a sensitivity comparison, not measured tensor projections. All three conversion-enabled calculations use the same grain realization. A conversion-disabled reference uses $d_{\rm rms}=0$ and omits the cubic three-to-one terms, while retaining coherent cubic pair--pair interactions. One common sign multiplies all quadratic channels. The model does not account for transverse grain orientation, polarization conversion, independent tensor projections, or frequency-dependent susceptibilities. Nonradial and radiation modes, optical rectification, harmonics above 4H, nonlinear absorption and Raman response are omitted. The fixed transverse index profile does not include a pump-dependent thermal lens; nonlinear changes of the spatial field can occur only through redistribution within the retained modal basis. The 1550-nm amplifier pump is represented only through phenomenological gain in 1H.

Under $u_a\mapsto u_a e^{ij_a\theta}$, each retained interaction is invariant. Consequently, in the conservative nonlinear step the weighted norm
\begin{equation}
E_{\rm tot}=\sum_a j_a\int |u_a|^2d\tau=\sum_a E_a
\end{equation}
is conserved. We integrate the nonlinear generator by the implicit midpoint rule with the phase averaging in Eq.~\eqref{eq:phaseaverage}, splitting steps at grain boundaries and applying the linear spectral operators symmetrically. The separate cumulative energy changes due to the quadratic and cubic terms satisfy
\begin{align}
E_a(z)-E_a(0)&=K_a^{(2)}+K_a^{(3)}+L_a-R_a,\\
\sum_a K_a^{(2)}&=\sum_a K_a^{(3)}=0.
\label{eq:harm_balance}
\end{align}
The cubic energy diagnostic includes all retained cubic channels and does not independently identify direct THG. Spectra are evaluated in four nonoverlapping carrier bands of nominal half-width $\omega_0/2$, further restricted to the material-dispersion range and retained guided branches. For $\lambda_0=2.316$~$\mu$m, the nominal intervals of 1H--4H in wavelength are approximately 1.544--4.632, 0.926--1.544, 0.662--0.926 and 0.515--0.662~$\mu$m before imposing the material-dispersion and guided-mode masks. The implemented material window is 0.405--4~$\mu$m. The band partition is contiguous in frequency, but the independent carrier envelopes and carrier-order selection rules do not retain every broadband mixing process when the spectra approach or cross band boundaries. In particular, the low-frequency intrapulse difference-frequency field is absent. The small spectral rejection in the present runs (Sec.~\ref{sec:harm_results}) indicates little energy removed by the implemented filters; it does not bound the effect of omitted nonlinear sources. The four-band representation is appropriate for investigating distinct harmonic bands and is not a substitute for a field-resolved, broadband propagation calculation of overlapping harmonics and difference-frequency radiation \cite{Gu2020,Vasilyev2021}. In particular, the reduced axial scalar model cannot reproduce the full transverse and polarization-dependent grain disorder considered in more comprehensive bulk simulations \cite{Gu2020,Gu2021}. The four-band calculation uses a finer propagation step and a longer temporal window than the fundamental-only model to accommodate harmonic walk-off.

\subsection{Spectral and spatial coherence}
A smooth averaged spectrum does not establish first-order coherence. Following the complex-field approach \cite{DudleyCoen2002,Dudley2006,Genier2019}, for independent, identically distributed realizations $s,s'$ we define
\begin{equation}
g_m^{(1)}(f,z)=\frac{\langle W_m^{(s)*} W_m^{(s')}\rangle}{\langle |W_m|^2\rangle}=\frac{|\langle W_m\rangle|^2}{\langle |W_m|^2\rangle}.
\end{equation}
For matched spatial collection of all orthogonal modes we use
\begin{equation}
g_{\rm MM}^{(1)}=\frac{\sum_m |\langle W_m\rangle|^2}{\sum_m\langle |W_m|^2\rangle}.
\label{eq:gmm}
\end{equation}
This is an intensity-weighted measure of pulse-to-pulse field reproducibility, not coherence after projection onto an arbitrary collection mode. At each frequency and saved distance the distinct-pair estimate is
\begin{equation}
\widehat g_{\rm MM}^{(1)}=\frac{\sum_m\big(|\sum_s W_m^{(s)}|^2-\sum_s |W_m^{(s)}|^2\big)}{(N_s-1)\sum_{m,s}|W_m^{(s)}|^2}.
\label{eq:pair}
\end{equation}
The numerator excludes self-pairs; the ratio has finite-sample uncertainty. Negative estimates are clipped to zero for display and energy-weighted metrics (which introduces an upward floor bias for incoherent weak components); values above one are clipped to one. Denote the clipped value by $g_c$. Display curves are masked below $-35$~dB of the relevant mean spectrum, in the frequency-density convention of the solver. The energy-weighted coherence and coherent blue-energy fraction are
\begin{align}
\mathcal C&=\frac{\int \overline S_f g_c\,df}{\int \overline S_f\,df},\\
Q_b^{\rm coh}&=\frac{\int_{\lambda<2\,\mu{\rm m}} \overline S_\lambda g_c\,d\lambda}{\int\overline S_\lambda\,d\lambda}.
\end{align}
The ensemble blue fraction uses the ratio of mean energies, not the unweighted mean of individual ratios. Spectral RIN is characterized by the standard deviation of the shot spectral intensities divided by their mean.

At the output the modal cross-spectral matrix $J_{mn}(f)=\langle W_m W_n^*\rangle$ describes spatial correlations. Its effective rank
\begin{equation}
M_{\rm eff}=\frac{(\mathrm{Tr}J)^2}{\mathrm{Tr}(J^2)}
\label{eq:rank}
\end{equation}
is unity for a rank-one coherent superposition (including a single dominant mode), and $M$ for $M$ equally populated mutually uncorrelated modes. Spatial rank and shot-to-shot optical coherence are distinct, since a common random phase can leave $J$ unchanged while destroying Eq.~\eqref{eq:gmm}.

The reference ensembles use Eq.~\eqref{eq:phase_only} only and consist of 32 shots with independent lognormal input-energy fluctuations of 4\% relative rms and a classical complex Gaussian noise seed with mean one photon per guided frequency bin per retained mode, $\langle |W_{\rm noise}(f)|^2\rangle=hf/\Delta f$, $\Delta f=1/(N_t\Delta t)$. Global optical phase, arrival time, relative modal phases and launch geometry remain fixed. This is a pump-referenced coherence study, not a full quantum noise or absolute frequency-comb coherence calculation.

\section{Simulation results and comparison with experiment}
\label{sec:results}
\subsection{Modal structure and characteristic lengths}
Four equivalent geometries are compared (Table~\ref{tab:reference}). The reference ensembles use 15~nJ of nominal guided energy, 100-fs pulses centered at 2.35~$\mu$m and propagation to 14~mm. Gain and absorption are absent. Case C retains five of seven carrier-guided radial branches; convergence with the remaining branches and with nonradial modes is not established. In the deterministic active-guide calculations the carrier is instead 2.316~$\mu$m. The deterministic comparison comprises 44 matched physical conditions (11 per geometry), with identical geometry, launch, propagation length and loss or chirp scenario for the two nonlinear models.
\begin{table*}[t]
\centering\small
\caption{Reference configurations and SPM/XPM ensemble results at 14~mm. Spectral edges use the outer $-20$-dB threshold on wavelength density. $f_{\rm HOM}$ is the input fraction in higher radial modes. The last two columns give total and coherence-weighted blue-energy fractions.}
\label{tab:reference}
\begin{tabular}{c c c c c c c c c c}
\hline
Case & $D$ ($\mu$m) & $\Delta n$ & $M$ & $f_{\rm HOM}$ (\%) & Blue ($\mu$m) & Red ($\mu$m) & $\mathcal C$ & $Q_b$ & $Q_b^{\rm coh}$\\\hline
A &30&0.020&4&1.52&2.070&2.690&0.9858&$4.24\times10^{-5}$&$4.00\times10^{-5}$\\
B &30&0.003&2&4.85&2.101&2.646&0.9904&$6.04\times10^{-6}$&$5.68\times10^{-6}$\\
C &50&0.020&5&29.21&2.153&2.573&0.9954&$3.05\times10^{-7}$&$1.42\times10^{-7}$\\
D &50&0.003&3&35.23&2.165&2.559&0.9963&$1.53\times10^{-7}$&$5.59\times10^{-8}$\\\hline
\end{tabular}
\end{table*}
\begin{figure*}[t]
\centering\includegraphics[width=0.86\textwidth]{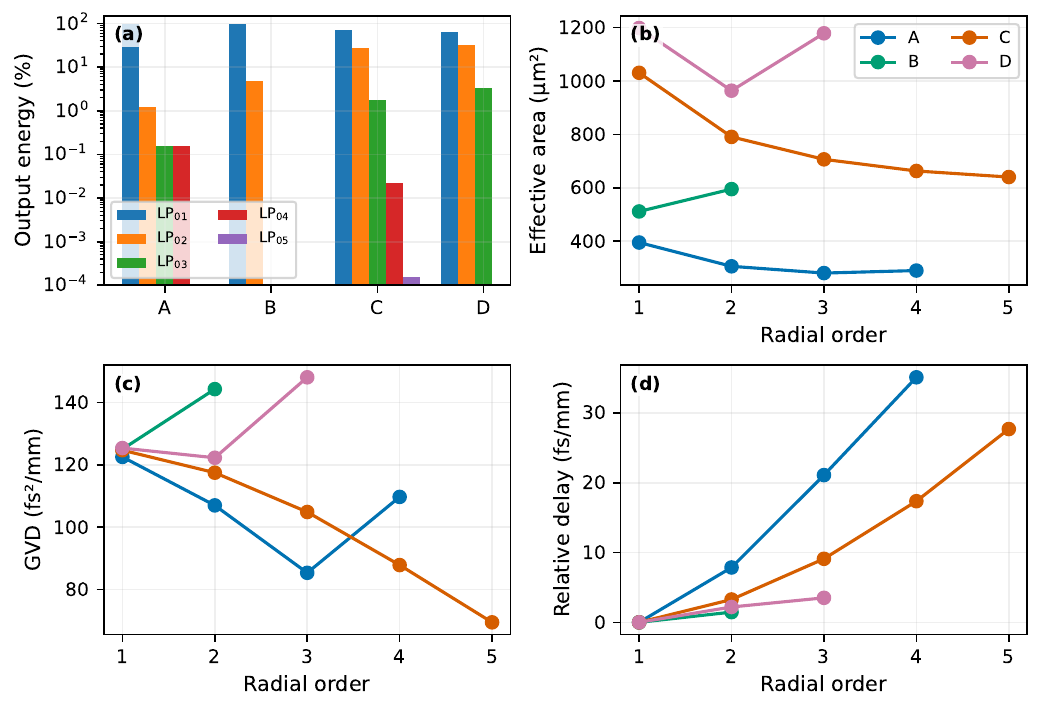}
\caption{Modal characteristics for A--D: modal energy fractions in the reference ensemble, effective areas, GVD and relative group delay in the active-guide geometry at 2.316~$\mu$m.}
\label{fig:new_modes}
\end{figure*}
Figure~\ref{fig:new_modes} shows that the 30-$\mu$m guides are predominantly excited in LP$_{01}$, whereas the 50-$\mu$m guides exhibit substantial LP$_{02}$ populations. In the latter, LP$_{02}$ carries about 27--32\% of the guided energy, with smaller contributions from higher radial orders. In the active-guide geometry the fundamental effective area increases from 395~$\mu$m$^2$ (A) to 1198~$\mu$m$^2$ (D). All retained modes have normal GVD at the pump: for case C the values range from 124.7~fs$^2$/mm for LP$_{01}$ to 69.4~fs$^2$/mm for LP$_{05}$. For case D the third radial mode instead has GVD of 148.1~fs$^2$/mm, illustrating that the dependence is not generally monotonic near cutoff.

The characteristic dispersion and SPM lengths are
\begin{equation}
L_D=T_0^2/|\beta_{2,1}|,\qquad L_{\rm NL}=(G_{11}P_{01})^{-1},
\end{equation}
where $P_{01}$ is the launched fundamental-mode peak power. At 15~nJ and 100~fs, $L_{\rm NL}$ is approximately 2.3~mm for A and 8~mm for C, whereas $L_D$ is approximately 26--27~mm. These estimates omit the additional XPM phase. The ratio $L_D/L_{\rm NL}$ characterizes the initial competition between dispersion and SPM, not the subsequent nonlinear evolution. In the active guide the nominal 49-fs duration reduces $L_D$ to about 6~mm and the smaller launched energy increases $L_{\rm NL}$. Temporal stretching during gain therefore matters even when the final pulse energy is high. For the phase-modulation terms a longitudinal diagnostic at fixed common retarded time is
\begin{equation}
B_m(\tau)=\int_0^L\sum_n G_{mn}|A_n(z,\tau)|^2\,dz.
\label{eq:accumulated_phase}
\end{equation}
This dimensionless integral tracks SPM/XPM accumulation including evolving powers and temporal overlap. In dispersive full-FWM propagation it is not the actual output spectral or temporal phase, since dispersion and coherent coupling also act. Evaluating it, together with the peak local intensity, in matched launch and pulse-duration scans would help quantify the spatial-temporal concentration of the nonlinear interaction.

The walk-off scale $L_{{\rm walk},mn}=\tau_{\rm FWHM}/|\beta_{1,m}-\beta_{1,n}|$ is about 15~mm between LP$_{01}$ and LP$_{02}$ in C for 49-fs pulses (3.27~fs/mm), and 5.4~mm for LP$_{03}$ (9.10~fs/mm). Lower contrast in D reduces these delays to 2.20 and 3.51~fs/mm, respectively, but increases the fundamental effective area. Thus confinement and temporal overlap can compete. The group-delay estimate is based on the initial duration; dispersion changes the overlap during propagation.

\subsection{Coherent intermodal energy exchange}
\begin{figure*}[t]
\centering\includegraphics[width=0.91\textwidth]{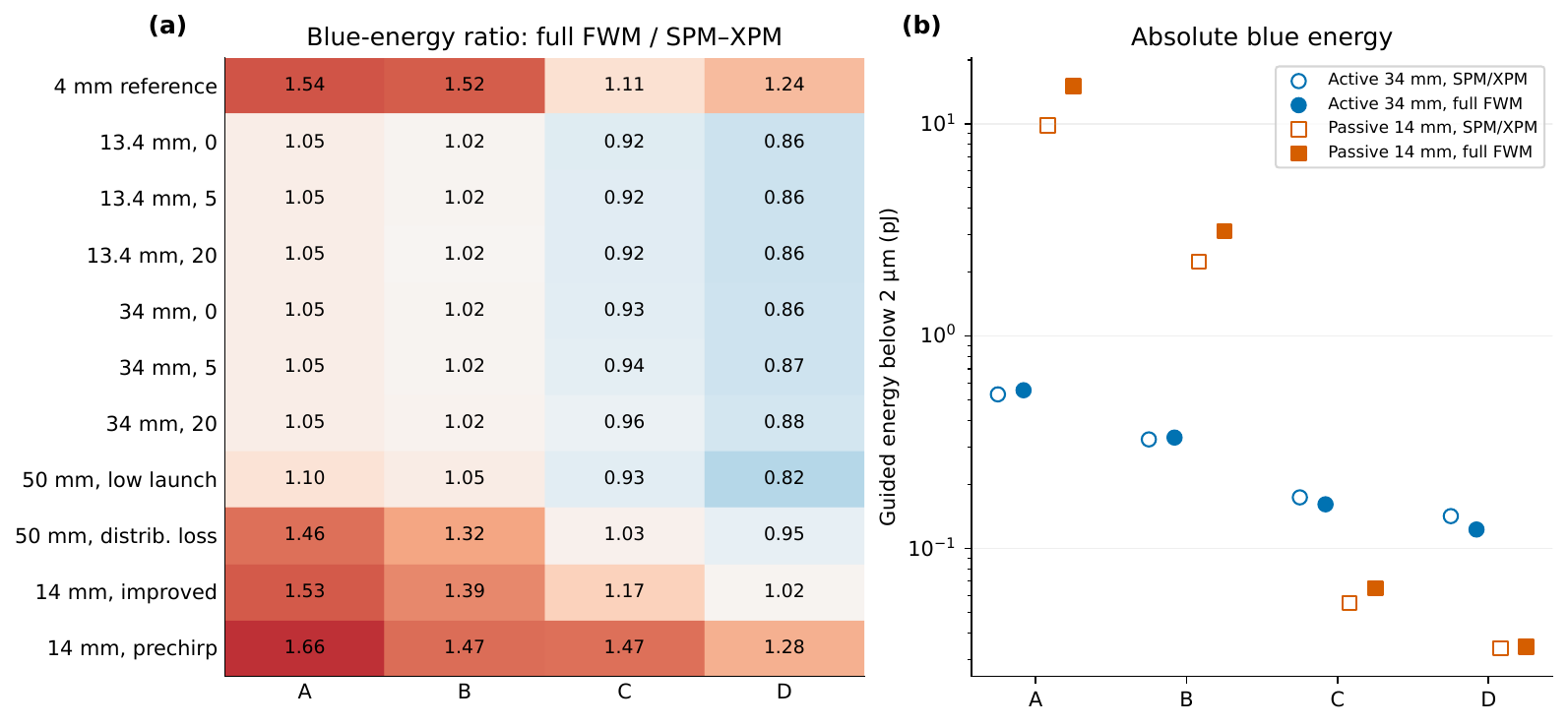}
\caption{Matched deterministic SPM/XPM and full-FWM calculations. (a) Ratio of guided energies below 2~$\mu$m for the 11 scenarios in each of A--D; active-guide numbers after the length denote peak absorption in dB/cm. (b) Absolute blue energy in the 34-mm zero-absorption amplifiers and prospective 14-mm passive guides with improved coupling. The logarithmic ordinate emphasizes that relative enhancement need not imply substantial absolute energy.}
\label{fig:fwmcomparison}
\end{figure*}
\begin{figure*}[t]
\centering\includegraphics[width=0.91\textwidth]{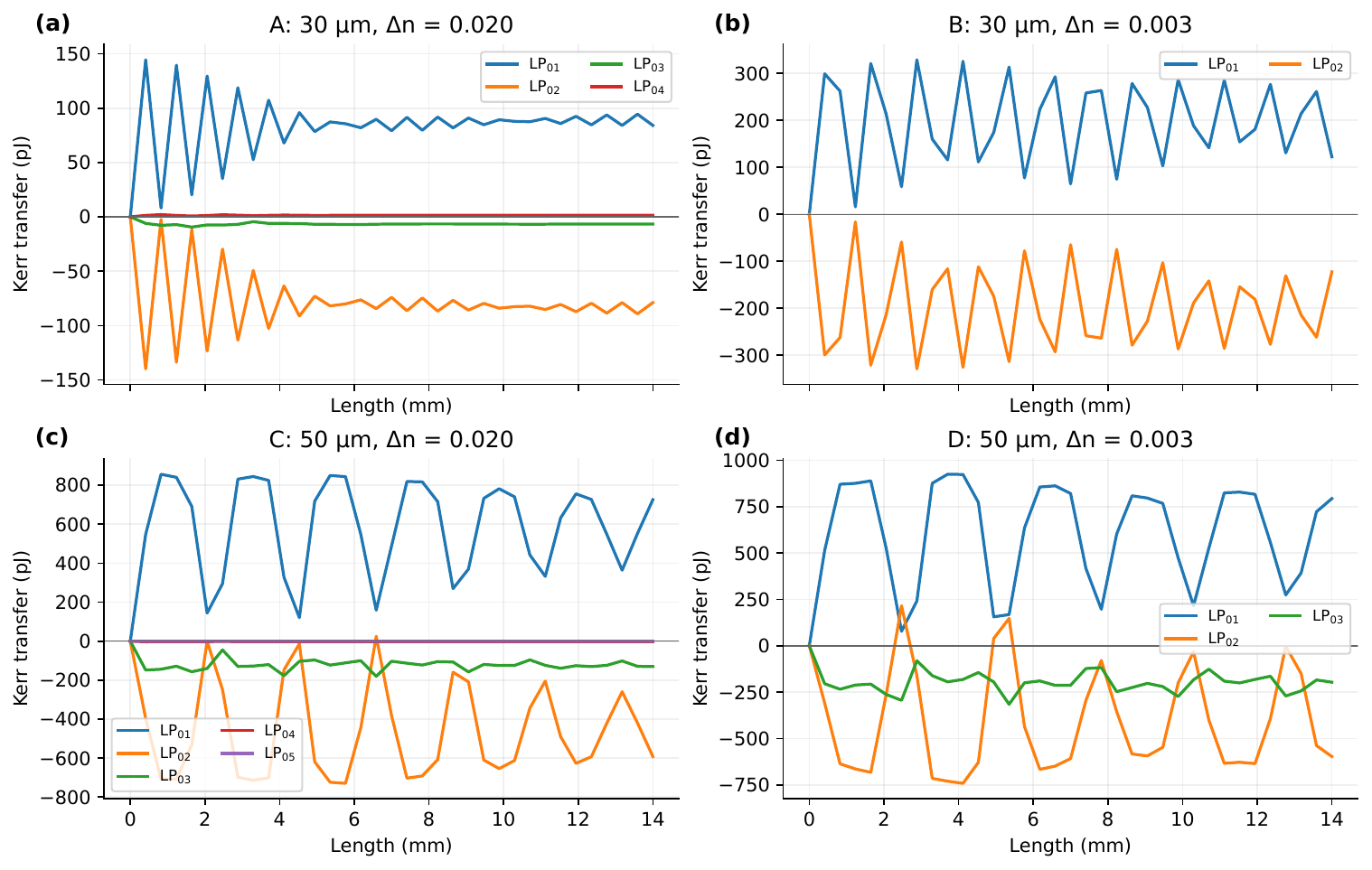}
\caption{Cumulative Kerr-driven modal energy change $K_m$ in the prospective 14-mm passive guides, for 18-nJ guided input pulses of 100-fs duration. Panels (a)--(d) correspond to A--D. The saved longitudinal samples show oscillatory energy exchange; their connecting lines are guides to the eye and do not resolve all rapid carrier-beating oscillations.}
\label{fig:fwm_modal}
\end{figure*}
The matched comparison (Fig.~\ref{fig:fwmcomparison}) demonstrates that coherent FWM can enhance or reduce the short-wavelength spectral contribution depending on geometry and launch. At 34~mm without absorption, the full-FWM model increases $E_b$ by 4.5 and 2.0\% in A and B but reduces it by 7.3 and 13.5\% in C and D. The effect is larger in some passive guides. In particular, with improved coupling the 14-mm guides A--D exhibit increases of 52.8, 39.3, 17.4 and 1.8\%, respectively. Absolute blue energies remain strongly dependent on confinement.

\begin{table*}[t]
\centering\small
\caption{Matched passive-guide comparison at 14~mm, 18~nJ guided energy, 100~fs and zero input GDD. PM: SPM/XPM. FWM: complete cubic interaction. $B_{20}$: outer $-20$-dB bandwidth. $f_{\rm HOM}$: fraction of energy in higher radial modes. $K_1$: net Kerr transfer to LP$_{01}$ in the full-FWM model.}
\label{tab:fwm_passive}
\begin{tabular}{c rr rr r rr r}
\hline
 & \multicolumn{2}{c}{$B_{20}$ (nm)} & \multicolumn{2}{c}{$E_b$ (pJ)} & Blue edge ($\mu$m) & \multicolumn{2}{c}{$f_{\rm HOM}$ (\%)} & $K_1$ (pJ)\\
Case & PM & FWM & PM & FWM & FWM & Input & FWM out & FWM\\\hline
A &686.7&713.8&9.836&15.026&2.0017&1.49&1.02&84.1\\
B &592.6&607.7&2.243&3.124&2.0433&4.76&4.08&122.5\\
C &455.2&469.1&0.0552&0.0648&2.1001&29.15&25.12&725.2\\
D &431.0&443.5&0.0338&0.0344&2.1110&35.12&30.71&793.7\\\hline
\end{tabular}
\end{table*}

Figure~\ref{fig:fwm_modal} and Table~\ref{tab:fwm_passive} reveal that the most pronounced coherent energy exchange occurs in C and D, where several modes are populated appreciably at the entrance. The net Kerr-driven increases of LP$_{01}$ energy are about 725 and 794~pJ, respectively, compared with 84 and 122~pJ in A and B. Most of this redistribution involves LP$_{02}$ and, in the wider guides, LP$_{03}$. Nevertheless, the blue energy is over two orders of magnitude smaller in C and D than in A. Energy transfer integrated over all frequencies is not a measure of transfer to large detunings. The nonlinear interaction may redistribute energy close to the pump while the intensity and temporal overlap available for generating the far wing remain limited. The output fundamental-mode fraction is not an independent measure of peak intensity either: pulse duration, phase and dispersion also matter.

The cumulative exchange is oscillatory and partially reversible. Preferential fundamental-mode enrichment for the specified centered launch does not demonstrate irreversible relaxation or nonlinear beam self-cleaning. Such a claim would require controlled variation of launch amplitudes and phases, nonradial modes and statistical robustness. The result instead demonstrates coherent intermodal energy redistribution whose magnitude and direction are not directly predictive of continuum bandwidth.

\subsection{Factors limiting fundamental short-wavelength extension}
\label{sec:blue_limits}
\begin{figure*}[t]
\centering\includegraphics[width=0.91\textwidth]{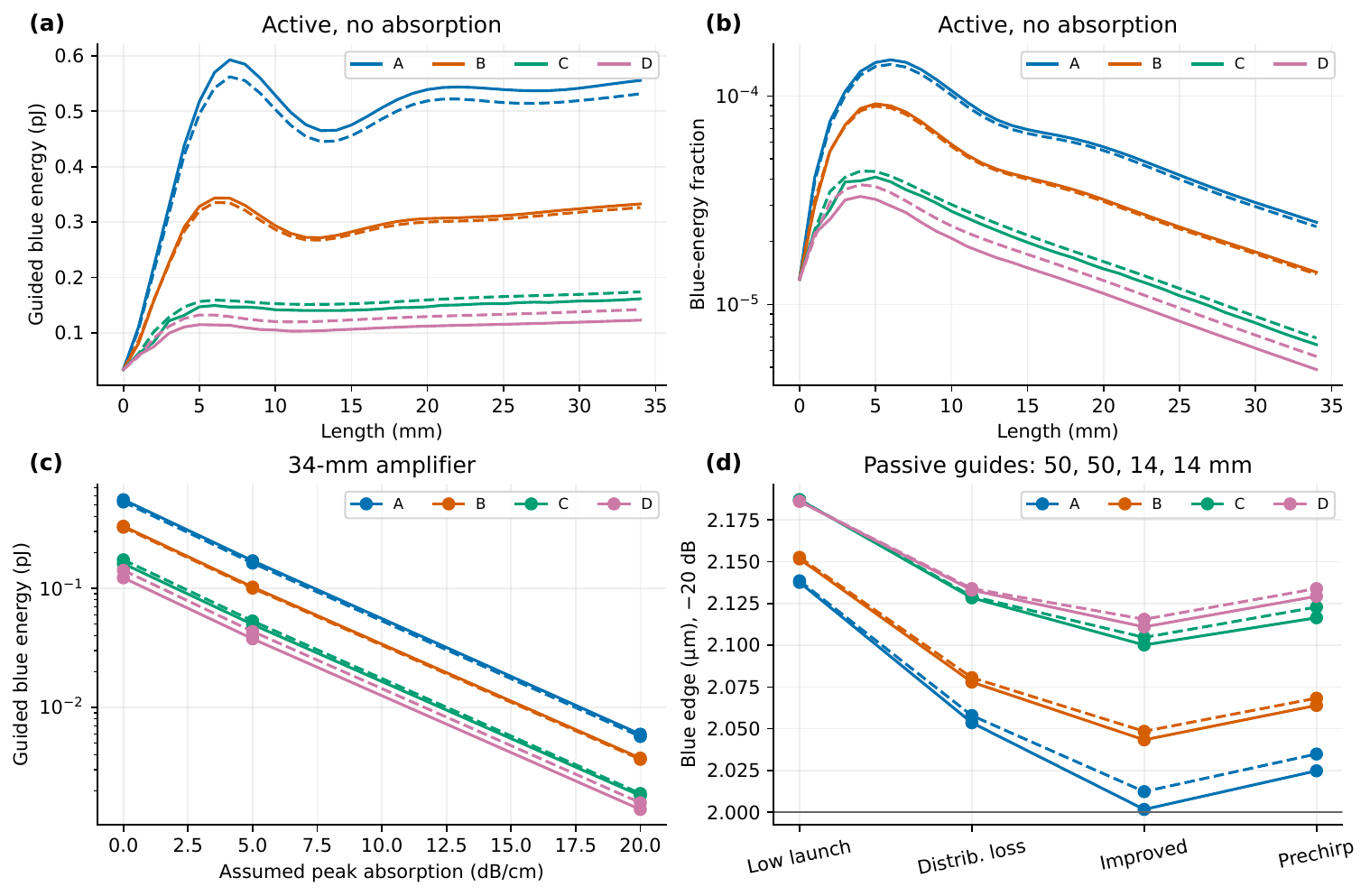}
\caption{Short-wavelength generation in the experimentally motivated calculations. (a) Absolute guided blue energy and (b) blue-energy fraction along the 34-mm zero-absorption amplifiers. (c) Output blue energy versus assumed peak absorption. (d) Outer $-20$-dB blue edge for passive guides with low launch, distributed loss (both 50~mm), improved launch and improved launch with $-1000$~fs$^2$ input GDD (both 14~mm). Solid curves denote full FWM; dashed curves denote SPM/XPM.}
\label{fig:blue_dynamics}
\end{figure*}
\paragraph{Frequency displacement and nonlinear phase.}
The 2-$\mu$m boundary is not a material cutoff in undoped ZnS. From $\lambda_0=2.316$~$\mu$m it corresponds to a frequency displacement of 20.45~THz (22.32~THz from 2.35~$\mu$m). A simple scale for the necessary nonlinear phase follows from the dispersionless SPM of an unchirped sech pulse, $\phi_{\rm NL}(\tau)=B\,\mathrm{sech}^2(\tau/T_0)$:
\begin{equation}
\max|\delta\omega|=\max|\partial_\tau\phi_{\rm NL}|=\frac{4B}{3\sqrt{3}T_0}.
\label{eq:spm_scale}
\end{equation}
Equating this scale to the required detuning gives $B\simeq4.6$~rad for a 49-fs pulse at 2.316~$\mu$m and $B\simeq10.3$~rad for a 100-fs pulse at 2.35~$\mu$m. These estimates are not spectral thresholds: finite seed bandwidth, dispersion, gain, chirp and intermodal interactions change the relation between peak phase and output spectral edge. In particular, the measured number of SPM lobes gives at most a rough phase estimate, not a prediction of blue-wing energy for a dispersive amplifier. The important point is that large frequency displacement requires a sufficiently intense and temporally localized interaction, rather than simply a high final pulse energy.

\paragraph{Intermodal phase matching.}
For a degenerate pump pair, the linear spectral phase mismatch for generation at $\omega_0\pm\Omega$ is
\begin{align}
\Delta k_{mnpq}(\Omega)&=\beta_n(\omega_0)+\beta_p(\omega_0)\nonumber\\
&-\beta_m(\omega_0+\Omega)-\beta_q(\omega_0-\Omega).
\label{eq:spectral_mismatch}
\end{align}
For a single mode and small detuning it reduces to $-\beta_{2,1}\Omega^2+O(\Omega^4)$; at the 2-$\mu$m boundary we use the full dispersion. For two LP$_{01}$ pump components, a blue LP$_{02}$ component at 2~$\mu$m and a red LP$_{01}$ component at 2.751~$\mu$m, the calculated mismatch at a 2.316-$\mu$m pump is approximately $+504$~m$^{-1}$ (C) and $+166$~m$^{-1}$ (D). The corresponding linear coherence lengths $\pi/|\Delta k|$ are 6.2 and 18.9~mm, compared with roughly 1.6~mm for fundamental-only mixing. At a 2.35-$\mu$m pump the same channel gives approximately $+185$ and $-157$~m$^{-1}$, respectively. Thus normal GVD at the pump does not prohibit all intermodal FWM channels. The estimates are linear and monochromatic; they omit the nonlinear propagation-constant shifts, finite pump bandwidth and actual time-dependent modal overlap. The full simulations nevertheless predict very little far-detuned energy in C and D. Favorable linear mismatch alone is insufficient: coupling strength, peak intensities, temporal overlap and interaction length must also permit significant growth. This is consistent with the importance of controlled modal excitation in intermodal FWM experiments \cite{Perret2019}.

\paragraph{Active Cr:ZnS guides.}
\begin{table}[t]
\centering\small
\caption{34-mm active guides without assumed short-wavelength absorption. PM and FWM denote the two nonlinear models. External output energies are from the full-FWM runs, whereas $E_b$ denotes guided blue energy.}
\label{tab:active}
\begin{tabular}{c rr rr r}
\hline
 &\multicolumn{2}{c}{FWHM (nm)} &\multicolumn{2}{c}{$E_b$ (pJ)} &$E_{\rm out}$\\
Case&PM&FWM&PM&FWM&(nJ)\\\hline
A&302&306&0.532&0.556&19.07\\
B&284&286&0.326&0.333&19.81\\
C&207&208&0.174&0.161&21.36\\
D&214&219&0.142&0.123&21.40\\\hline
\end{tabular}
\end{table}
The experimental seed width of 174~nm increases to 193 and 305~nm after 13.4 and 34~mm. The smaller equivalent cores produce widths closer to the measured values (Table~\ref{tab:active}), but the simulated output energies remain below the maximum measured 25.7~nJ. The assumed transform-limited 49-fs seed is substantially narrower than the measured input. For the geometry-C four-band Kerr-only control, the fundamental width increases from about 115 to 209.5~nm (a factor of about 1.82), whereas the measured 34-mm result increases from 174 to 305~nm (a factor of 1.75). These ratios are closer than the absolute output widths, but do not establish quantitative agreement because the input spectral shapes, spectral phase, gain and spatial excitation are not matched. Simulations using the measured seed spectrum and experimentally constrained phase are required before assigning the discrepancy to the nonlinear coefficients or waveguide parameters. Agreement in width is not a unique reconstruction of confinement or gain; the actual waveguides are not equivalent to a measured 30-$\mu$m step-index core. In addition, the spectrometer limit of 2.6~$\mu$m excludes the frequency-symmetric red counterpart of 2~$\mu$m (2.751~$\mu$m for the 2.316-$\mu$m seed). The measurements therefore cannot establish the complete red--blue spectral asymmetry.

In the active waveguide, the pulse energy builds up progressively while the normal GVD stretches the pulse on a scale of about 6~mm. The local nonlinear phase depends on modal peak powers and temporal overlap, not on the final amplified energy. The larger guides additionally distribute the energy over modes with larger effective areas and different group velocities. FWM can redistribute this energy but cannot generally overcome the limitation of the available nonlinear interaction. Figures~\ref{fig:blue_dynamics}(a,b) show that $E_b$ initially grows, can pass through a maximum and subsequently change nonmonotonically. Between the 13.4- and 34-mm zero-absorption endpoints the absolute blue energy increases while its relative fraction decreases. This is predominantly spectral dilution by central-band amplification, not evidence of absorption. The ideal 49-fs seed itself has a small blue tail ($Q_b\simeq1.32\times10^{-5}$); the output blue energy includes this tail.

Even with the complete cubic interaction and zero assumed absorption, all modeled 34-mm amplifiers carry less than 1~pJ below 2~$\mu$m. The assumed 20~dB/cm peak absorption further reduces this energy by factors of about 88--94 [Fig.~\ref{fig:blue_dynamics}(c)]. Thus Cr$^{2+}$ absorption can reinforce, but is not required to reproduce, the weak blue extension within the adopted model. The conclusion is a statement of sufficiency of the modeled limitations, not a unique identification of the experimental cause. Measured gain, absorption, coupled energy, modal content, input spectral phase and detector throughput are needed to separate their contributions experimentally.

\paragraph{Passive ZnS guides.}
The measured total transmission of 11\% permits both low launch efficiency with negligible distributed loss and stronger launch with distributed attenuation. Both yield approximately 2.83~nJ external output for the modeled 25.7-nJ incident pulse, yet their peak powers near the entrance and spectral evolution differ. The measured 154-mW output at 1.4~W incident power would instead correspond to 2.20~nJ at 70~MHz. For C, the phase-modulation blue fractions differ by about two orders of magnitude, $2.18\times10^{-9}$ versus $2.18\times10^{-7}$. The nonlinear interaction therefore depends on where the loss occurs, not merely on total transmission. The FWM model does not qualitatively alter this conclusion [Figs.~\ref{fig:fwmcomparison} and \ref{fig:blue_dynamics}(d)].

The prospective 14-mm guide with 70\% launch and negligible distributed loss offers much stronger spectral broadening, particularly for A (Table~\ref{tab:fwm_passive}). In A, FWM shifts the $-20$-dB edge from 2.0124 to 2.0017~$\mu$m and increases $E_b$ from 9.84 to 15.03~pJ, corresponding to only $8.35\times10^{-4}$ of the guided output energy. Over 99.8\% of this blue energy resides in LP$_{01}$. Even this favorable case does not constitute efficient broadband generation below 2~$\mu$m. The tested input GDD of $-1000$~fs$^2$ reduces the broadening for the modeled scenarios; a joint optimization of input chirp, energy and length is needed. These prospective calculations use idealized launch, pulse and loss conditions, not a fit to the passive experiment.

\subsection{Implications for source design}
For an integrated multicolor source, gain and conversion should be optimized jointly rather than maximizing nonlinear modal exchange alone. A smaller effective area and appropriate launch can increase nonlinear intensity; loss, dispersion, damage threshold and the additional guided modes must be considered together. If an overlapping continuum rather than distinct harmonics is the objective, a complementary architecture is to compress the amplified pulse and couple it into a shorter, strongly confined passive guide. These two functions need not have the same optimum length or confinement. The examples of semiconductor-waveguide dispersion engineering \cite{Turpaud2025,Zhang2026,Lemoine2026} and low-noise normal-dispersion propagation \cite{Rao2026} motivate such design studies without implying that their performance transfers directly to ZnS. The four-band calculations below quantify the benefits and trade-offs of combining amplification and nonlinear conversion in one element.

\subsection{Multimode harmonic generation and competition with broadening}
\label{sec:harm_results}
The four-band calculations use geometry C (50-$\mu$m diameter, $\Delta n=0.02$), length 34~mm, a 3-nJ incident 49-fs sech pulse at 2.316~$\mu$m and a centered Gaussian launch with 10-$\mu$m radius. The guided input energy is 2.55~nJ; five fundamental radial modes and four modes per higher band are retained. The prescribed gain has peak 74.21~m$^{-1}$, and all background and harmonic losses are set to zero. The study grid comprises 65536 points at 2~fs (131.072~ps window), 801 nominal dispersion samples per band and a maximum step of 5~$\mu$m for the parameter scan. The actual settings and complex fields are confirmed by the saved model structures. Four cases are considered: a Kerr-only reference (H02), reduced conversion at $d_{\rm rms}=5$~pm/V (H04), intermediate conversion at 10~pm/V (H05), and strong conversion at 20~pm/V (H01). The three conversion-enabled cases retain all quadratic and cubic channels and share the same 1123-grain realization. The reference retains the cubic pair--pair interactions but disables quadratic and cubic three-to-one conversion; all higher bands remain empty. The linear operator, launch, temporal and dispersion grids, gain and maximum step are identical across the series. The reference does not subdivide the longitudinal steps at the inactive grain boundaries, so the longitudinal meshes are not strictly identical. Across the four runs the maximum normalized modal balance residual is $1.51\times10^{-12}$; the maximum net quadratic and cubic conservation residuals are $6.18\times10^{-15}$ and $2.83\times10^{-16}$, respectively. The largest saved temporal-edge fraction is $2.83\times10^{-14}$ and the largest propagation rejection is $5.31\times10^{-12}$ of the initial energy. These checks establish numerical energy accounting, not phase convergence: the largest carrier mismatch is $1.13\times10^6$~m$^{-1}$ ($|\Delta\beta|h\simeq5.65$ at the maximum step). Longitudinal-step convergence was tested at 10~pm/V using maximum steps of 5, 2.5 and 1.25~$\mu$m (H05, N05 and N06), with identical grain realization, launch, gain, modal basis and temporal grid. The final refinement changes the 1H--4H energies by $+0.008$, $+0.063$, $+0.053$ and $+0.47\%$, respectively; the finest-resolution values are 17.454 and 3.253~nJ for 1H and 2H, and 32.487 and 0.536~pJ for 3H and 4H. The interpolated fundamental FWHM and the absolute blue-wing energy change by less than 0.4\% between the two finest steps. The higher-order radial-mode fractions change by less than 0.16 percentage points, and the original temporal energy intervals $T_{90}$ by less than 0.12\%. The squared normalized field overlap
\begin{equation}
\mathcal O_j(h,h')=\frac{\left|\sum_m\int A_{j,m}^{*}(t;h)A_{j,m}(t;h')\,dt\right|^2}{E_{jH}(h)E_{jH}(h')}
\label{eq:step_overlap}
\end{equation}
exceeds 0.9995 for all four bands at the two finest steps; for 4H it improves from 0.9600 (5 versus 2.5~$\mu$m) to 0.99951 (2.5 versus 1.25~$\mu$m). This is deterministic numerical agreement up to a common phase and amplitude, not shot-to-shot coherence. The normalized modal energy-balance residual remains below $3.5\times10^{-12}$. Thus the main spectral and spatiotemporal observables are insensitive to this final refinement at 10~pm/V. Separate cumulative quadratic and cubic energy transfers remain more sensitive (Sec.~\ref{sec:harm_robustness}). The following parameter comparisons and existing figures retain the common 5-$\mu$m step. The refinement does not validate the entire coefficient scan, the phase-averaging approximation independently, or the spectral grid and modal truncation.

\begin{figure*}[t]
\centering\includegraphics[width=0.95\textwidth]{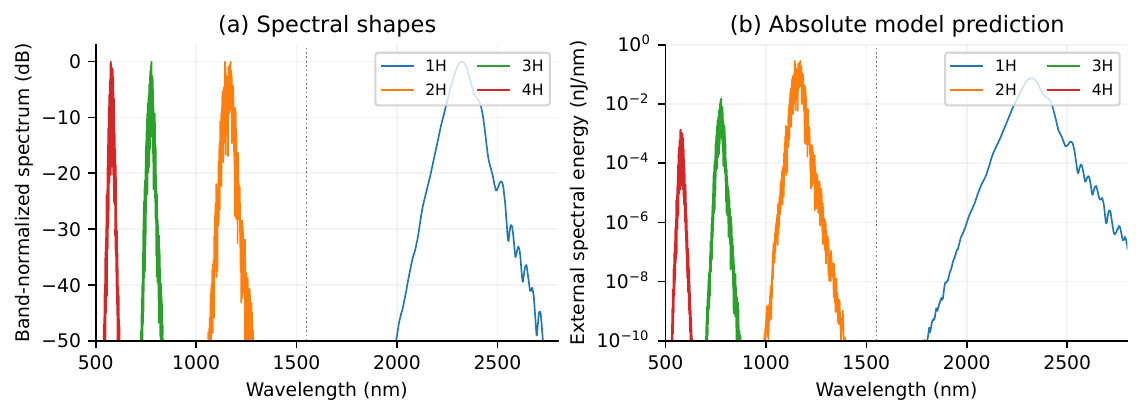}
\caption{Calculated four-band spectrum for the exploratory 34-mm geometry-C amplifier at $d_{\rm rms}=20$~pm/V (H01). Absolute external spectral densities include the modeled Fresnel facet transmissions; independently normalized bands illustrate their shapes for qualitative comparison with Fig.~\ref{fig:4HarmonicsSpectra}. Relative experimental band heights are not calibrated conversion efficiencies. No residual pump peak is synthesized.}
\label{fig:harm_spectra}
\end{figure*}

\begin{figure*}[t]
\centering\includegraphics[width=0.95\textwidth]{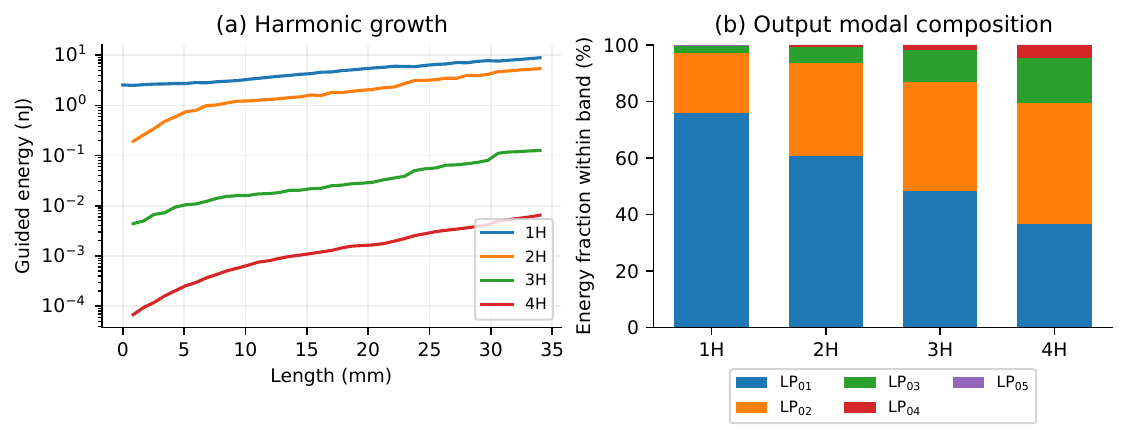}
\caption{Calculated harmonic energy growth and radial-mode populations for geometry C at $d_{\rm rms}=20$~pm/V (H01). The harmonic powers are guided predictions for a single assumed grain realization with zero propagation loss, not measured conversion efficiencies.}
\label{fig:harm_growth}
\end{figure*}

For the 20-pm/V reference, Fig.~\ref{fig:harm_spectra} reproduces the occurrence of the four harmonic bands near 2316, 1158, 772 and 579~nm. Fine structure in the calculated spectra is consistent with coherent interference of contributions generated along the disordered guide; similarity in band positions does not establish the correctness of the assumed grain statistics. The absolute output energies (Table~\ref{tab:harm_metrics}) show strong SHG, with 2H carrying 37.5\% of total guided energy. The net quadratic energy transfer from 1H is 5.53~nJ, balanced primarily by 2H and smaller contributions to 3H and 4H. The net cubic energy exchanges between harmonic bands are much smaller in this calculation. This does not isolate direct THG from cascaded quadratic conversion: interference and back-conversion can change the net energy exchange. Selective removal of interaction classes is required.

\begin{table*}[t]
\centering\small
\caption{Derived output characteristics of the four-band geometry-C calculation at $d_{\rm rms}=20$~pm/V. $E$ is guided energy, $E_{\rm ext}$ includes the facet transmission, $f_{\rm HOM}$ is the fraction of energy in higher-order radial modes, $\bar\tau$ is the energy centroid in the common retarded frame, and $T_{90}$ contains the central 90\% of the energy. $T_{90}^{(0)}$ is calculated with all individual modal spectral phases removed.}
\label{tab:harm_metrics}
\begin{tabular}{c r r r r r r r}
\hline
Band & $E$ (pJ) & $E_{\rm ext}$ (pJ) & $f_{\rm HOM}$ (\%) & $\bar\tau$ (ps) & $T_{90}$ (ps) & $T_{90}^{(0)}$ (ps) & FWHM (nm)\\\hline
1H & 8873.59 & 7544.77 & 24.13 & 0.029 & 0.362 & 0.105 & 81.9\\
2H & 5393.21 & 4569.22 & 39.41 & 2.547 & 5.700 & 3.950 & 33.3\\
3H & 125.88 & 106.03 & 51.59 & 5.828 & 15.945 & 7.682 & 13.1\\
4H & 6.492 & 5.418 & 63.29 & 13.387 & 32.332 & 17.329 & 14.9\\\hline
\end{tabular}
\end{table*}

The strong harmonic conversion in this exploratory model is not quantitatively established by the experiment. The external fundamental energy is 7.54~nJ, whereas the maximum measured output corresponds to 25.7~nJ; even the sum of modeled external harmonic energies is only 12.23~nJ. Moreover, the fundamental FWHM is 81.9~nm, compared with the measured 305~nm at 34~mm and 208~nm in the previous fundamental-only geometry-C simulation. The 305-nm outer $-20$-dB interval of the four-band spectrum must not be confused with its FWHM. The measured seed spectrum and chirp, distributed gain under depletion, actual effective quadratic response and harmonic losses remain uncertain. The conversion-disabled and reduced-conversion calculations below help isolate the modeled effect of frequency conversion, but independent measurements of absolute harmonic powers, the seed spectrum and the gain remain necessary for quantitative interpretation.

\subsubsection{Spatial and temporal structure of the higher harmonics}
\begin{figure*}[t]
\centering\includegraphics[width=0.92\textwidth]{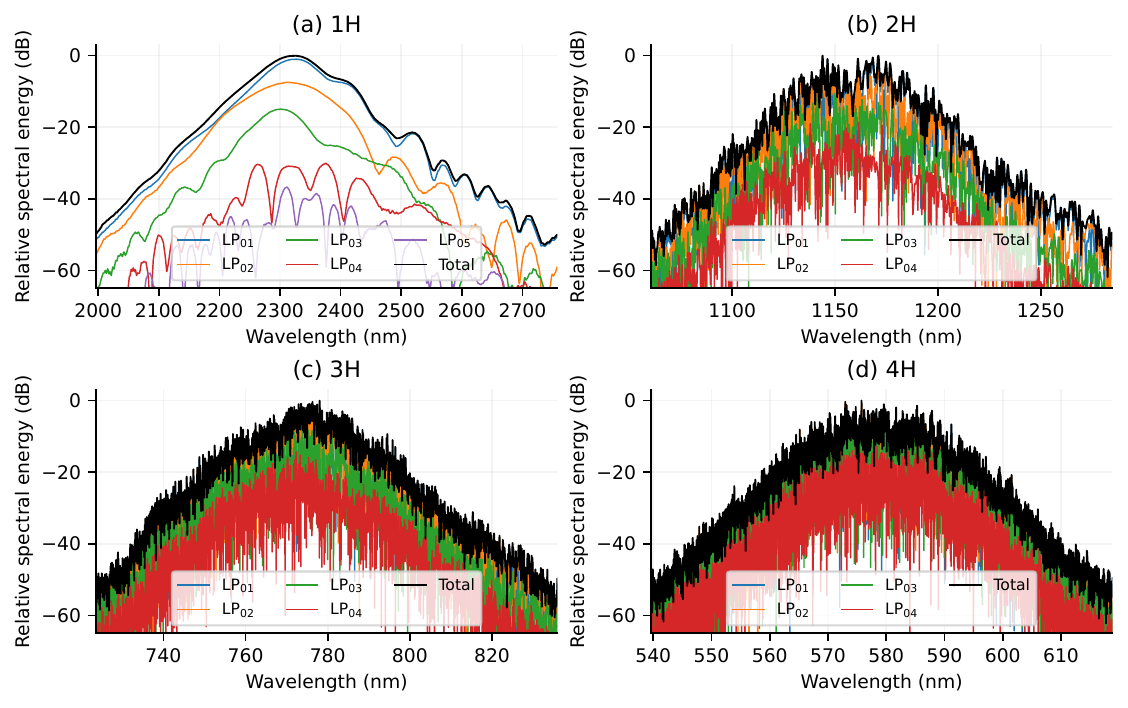}
\caption{Mode-resolved spectral densities at 20~pm/V within the four harmonic bands, normalized to the corresponding total band maximum. The harmonic spatial composition differs substantially from that of the fundamental field.}
\label{fig:harm_modal_spectra}
\end{figure*}
\begin{figure*}[t]
\centering\includegraphics[width=0.92\textwidth]{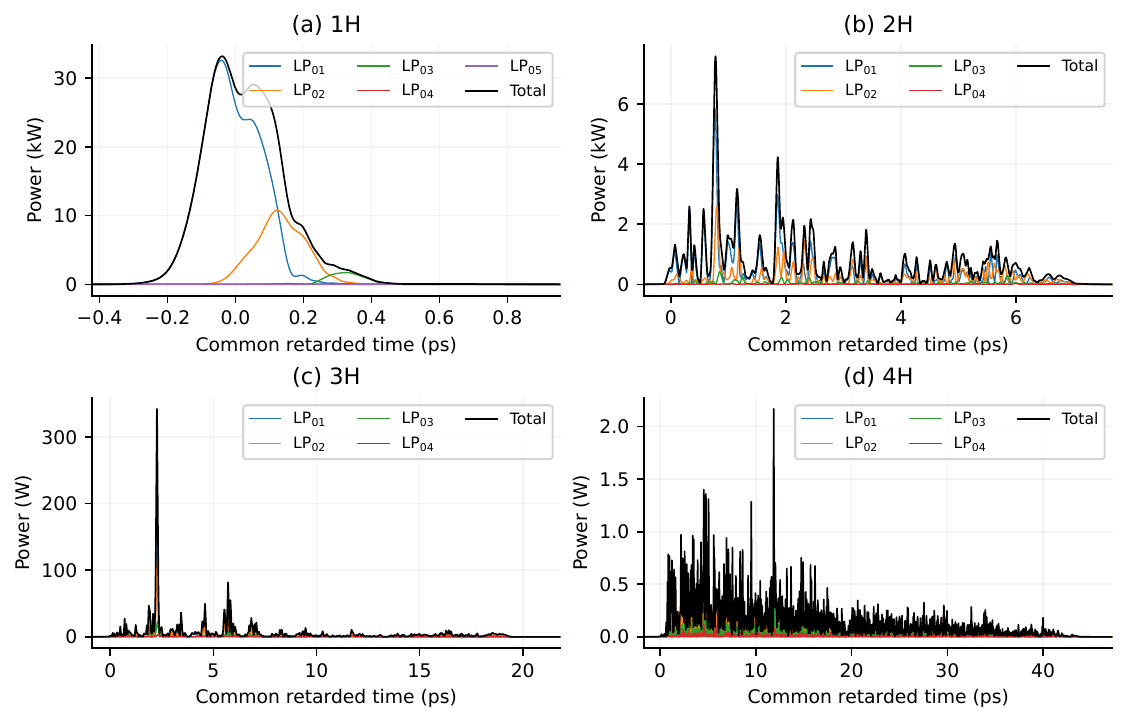}
\caption{Calculated output modal temporal profiles at 20~pm/V in the common retarded-time frame, with the total band profile. Different time ranges reveal the increasing temporal extent and delays of the higher harmonics.}
\label{fig:harm_modal_time}
\end{figure*}
At 20~pm/V the higher harmonics exhibit increasingly pronounced multimode character (Figs.~\ref{fig:harm_growth} and \ref{fig:harm_modal_spectra}). The higher-order radial-mode fraction increases from 24.1\% in 1H to 39.4, 51.6 and 63.3\% in 2H--4H. In 4H the LP$_{02}$ mode carries more energy than LP$_{01}$ (2.77 versus 2.38~pJ). Meanwhile, the fundamental LP$_{01}$ fraction increases from 70.85\% at the input to 75.87\% at the output. The transverse nonlinear source differs from the incident spatial field: the quadratic polarization at 2H involves products of the 1H modal profiles and the signed overlaps with each 2H mode. Cascaded interactions involve additional sets of transverse overlaps. Their relative strength depends on phase mismatch, temporal overlap, dispersion and the assumed grain configuration. Hence even a predominantly fundamental-mode input can produce strongly multimode radiation in the higher bands. These populations are conditional on the chosen excitation and mode basis, especially the truncation of the visible bands; no universal dependence on harmonic order is inferred.

The higher harmonic radiation is not simply a sequence of progressively shorter replicas of the incident pulse. Figure~\ref{fig:harm_modal_time} shows complex multi-peaked temporal structures. Define the energy centroid $\bar\tau_j=\int\tau P_j(\tau)d\tau/\int P_j(\tau)d\tau$ and $T_{90}=\tau_{95\%}-\tau_{5\%}$ from the cumulative energy of $P_j=\sum_m|A_{j,m}|^2$. The LP$_{01}$ relative group delays are approximately 185, 553 and 1191~fs/mm for 2H, 3H and 4H. With a 49-fs input the corresponding initial walk-off lengths are about 264, 89 and 41~$\mu$m. Radiation generated at position $z'$ can arrive with delay $[\beta_{1,j}-\beta_{1,1}](L-z')$, in a simplified dispersionless picture. Distributed conversion along the guide therefore produces extended harmonic waveforms even for a femtosecond seed. Dispersion, cascading and interference modify this mapping. The calculated $T_{90}$ increases from 0.362~ps for 1H to 5.70, 15.95 and 32.33~ps for 2H--4H. Within a harmonic band the modal centroids also differ: in 4H LP$_{01}$ and LP$_{04}$ differ by about 3.3~ps. Their different generation histories, not just intraband group delays, may contribute to this temporal separation.

\subsubsection{Spectral phase and temporal compressibility}
\begin{figure*}[t]
\centering\includegraphics[width=0.83\textwidth]{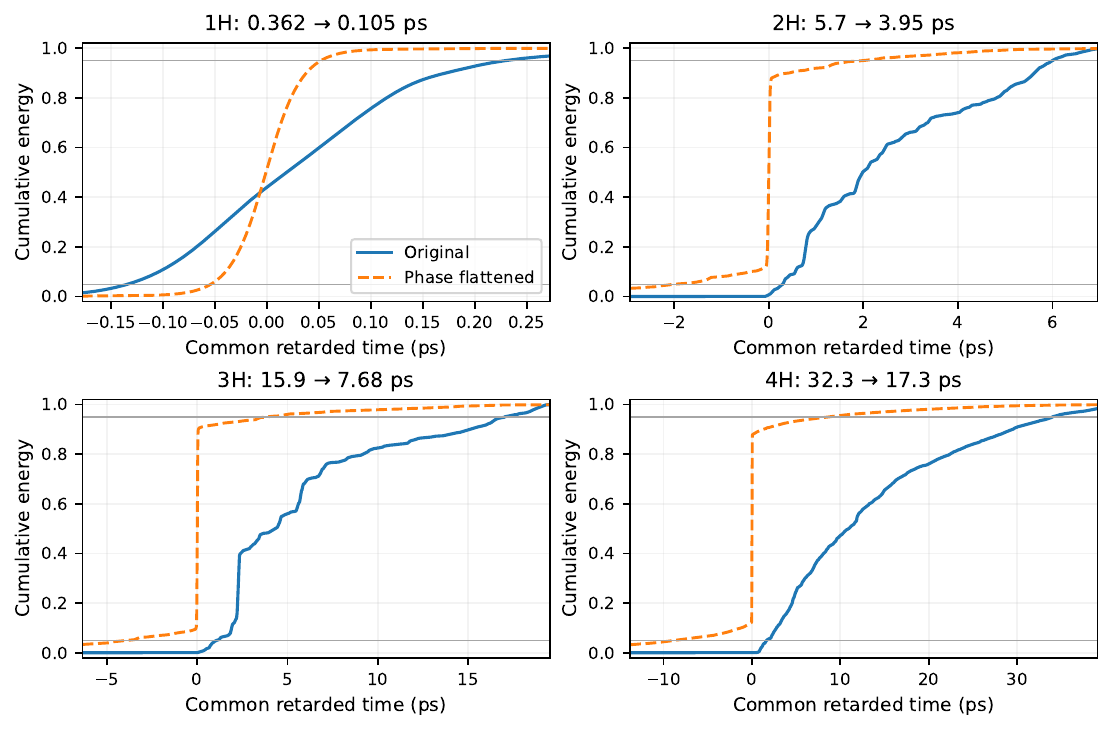}
\caption{Cumulative temporal energy at 20~pm/V for the original complex fields and after independent spectral-phase removal in every retained spatial mode. Horizontal lines indicate the 5\% and 95\% quantiles. The time origin is shared by all bands; phase removal also removes modal delays. The comparison represents a numerical reference, not a single experimental compressor.}
\label{fig:harm_phase}
\end{figure*}
The complex output fields at 20~pm/V permit independent examination of spectral amplitude and phase. We reconstruct each temporal field after replacing $W_{j,m}(f)$ by $|W_{j,m}(f)|$, preserving its modal energy and spectral density. The reconstruction of the original fields from the saved spectra agrees with the stored fields to relative norm error $4.0\times10^{-16}$. Independent phase flattening reduces $T_{90}$ of the spatially integrated fundamental to 105~fs, whereas 2H--4H retain durations 3.95, 7.68 and 17.33~ps (Fig.~\ref{fig:harm_phase}). Thus strongly modulated spectral amplitudes alone support extended temporal pedestals in the phase-flattened reference. Spectral-phase removal can nevertheless increase the peak spatially integrated power by factors of approximately 3.9, 11.1, 6.8 and 73.9 in 1H--4H. These reference values assume independent, perfect spectral-phase control of every mode and coincident phase-flattened maxima; they are not achievable-compressor specifications or a proof that $T_{90}$ is minimized over all spectral phases. Temporal spreading and phase fluctuations of randomly generated harmonics have also been discussed in bulk Cr:ZnS \cite{Vasilyev2021}. The present result quantifies the residual temporal extent after independent modal phase removal in the retained waveguide modes; it is not a claim that long harmonic waveforms are unique to waveguides. The findings motivate spatiotemporal characterization and control rather than identifying optical bandwidth with a short pulse duration.

\subsubsection{Competition between harmonic conversion, amplification and fundamental spectral broadening}
\label{sec:harm_competition}
\begin{figure*}[t]
\centering\includegraphics[width=0.98\textwidth]{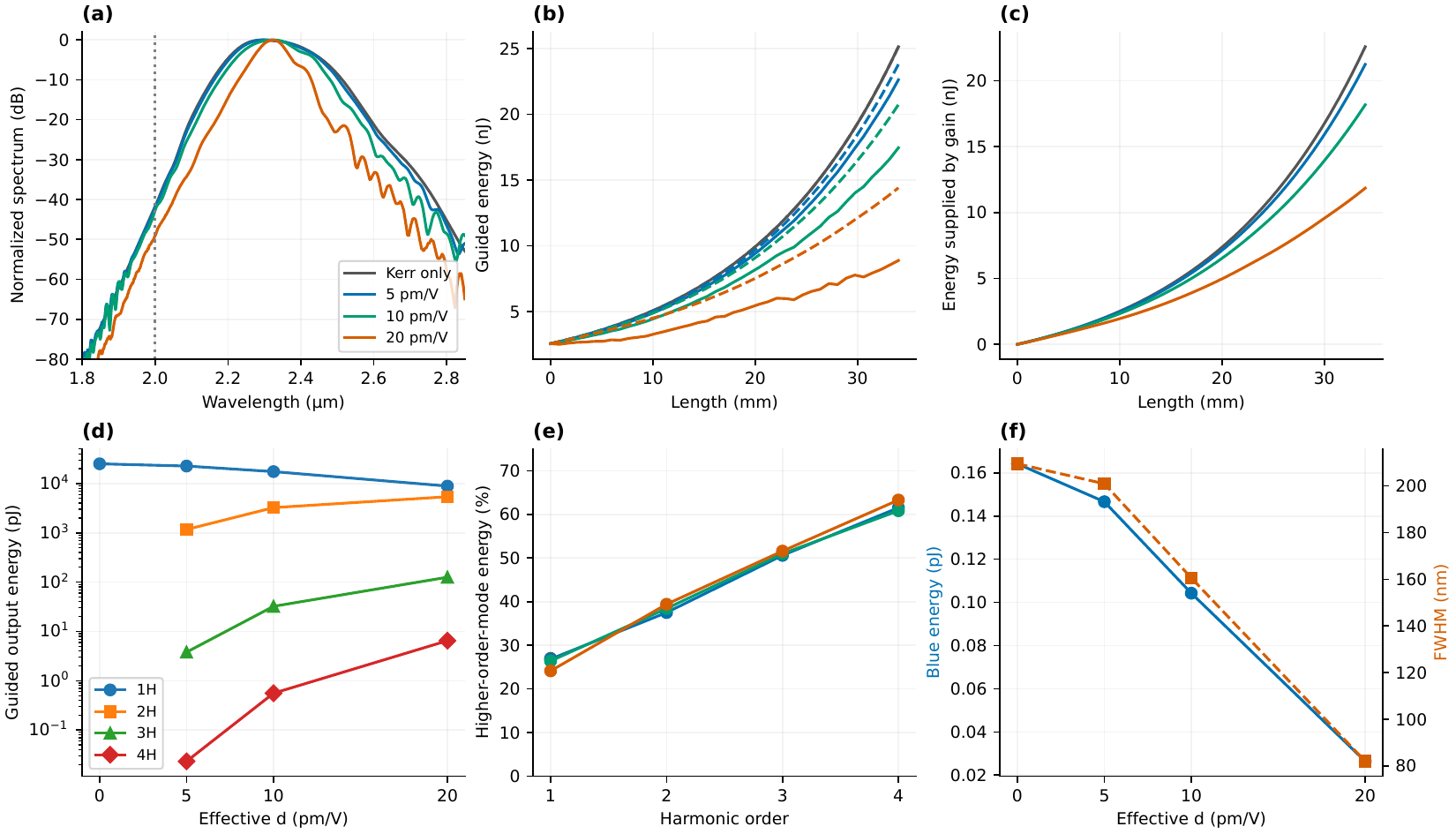}
\caption{Comparison of the Kerr-only control and the three conversion-enabled calculations (5, 10 and 20~pm/V) for the 34-mm geometry-C amplifier. (a) Independently normalized fundamental spectra; (b) guided fundamental (solid) and total four-band energy (dashed); (c) cumulative energy supplied by gain; (d) guided output energies; (e) higher-order radial-mode fractions; (f) absolute blue-wing energy and fundamental FWHM. The zero-coefficient control also excludes cubic three-to-one conversion, so only the three nonzero-coefficient points constitute a strictly single-parameter scan. Empty harmonic bands have no defined modal fraction and are omitted. Lines connecting the calculated points are guides to the eye.}
\label{fig:harm_competition}
\end{figure*}

\begin{table*}[t]
\centering\small
\caption{Comparison of the four parameter-scan calculations (common maximum step 5~$\mu$m). All energies are guided unless stated otherwise. $G$ is the cumulative energy added by the linear gain; $Q_H=\sum_{j=2}^4 E_{jH}/E_{\rm tot}$ is the higher-harmonic share of total output energy; $Q_b=E_b/E_{1H}$ is the relative fundamental energy below 2~$\mu$m. $B_{20}$ is the outer $-20$-dB bandwidth. The Kerr-only control also disables cubic three-to-one conversion. Blue energies are summed directly on the uniform frequency grid.}
\label{tab:harm_competition}
\begin{tabular}{l r r r r}
\hline
Quantity & H02: Kerr only & H04: 5~pm/V & H05: 10~pm/V & H01: 20~pm/V\\\hline
Fundamental output (nJ) & 25.126 & 22.616 & 17.448 & 8.874\\
Total output (nJ) & 25.126 & 23.789 & 20.724 & 14.399\\
$G$ (nJ) & 22.576 & 21.239 & 18.174 & 11.849\\
2H output (pJ) & 0 & 1168.77 & 3243.09 & 5393.21\\
3H output (pJ) & 0 & 3.803 & 32.331 & 125.882\\
4H output (pJ) & 0 & 0.0232 & 0.5584 & 6.492\\
$Q_H$ (\%) & 0 & 4.93 & 15.81 & 38.37\\
Fundamental FWHM (nm) & 209.50 & 200.94 & 160.58 & 81.93\\
$B_{20}$ (nm) & 492.58 & 481.90 & 442.14 & 305.13\\
Blue edge at $-20$~dB ($\mu$m) & 2.0974 & 2.1018 & 2.1158 & 2.1686\\
$E_b$ (pJ) & 0.1642 & 0.1466 & 0.1043 & 0.0264\\
$Q_b$ ($10^{-6}$) & 6.535 & 6.484 & 5.976 & 2.974\\\hline
\end{tabular}
\end{table*}

The reduced-conversion calculation permits generation of all four bands while largely preserving fundamental spectral broadening (Fig.~\ref{fig:harm_competition}, Table~\ref{tab:harm_competition}). At 5~pm/V the harmonic bands contain 4.93\% of the total guided output energy and the fundamental FWHM decreases by only 4.1\% relative to the Kerr-only control. The absolute blue-wing energy decreases by 10.7\%, but $Q_b$ changes by less than 1\%. At 10~pm/V, the harmonic share reaches 15.81\%, the FWHM decreases by 23.4\%, and the absolute blue-wing energy decreases by 36.5\%; its normalized contribution decreases by only 8.6\%. Thus the decrease of absolute blue energy at weak and intermediate conversion is mainly associated with the decrease of fundamental energy, as expressed by $E_b=E_{1H}Q_b$. At 20~pm/V, the harmonic share increases to 38.37\%, the fundamental FWHM decreases by 60.9\%, and both absolute and relative blue energies are strongly suppressed (83.9 and 54.5\%, respectively). The three nonzero-coefficient points show progressive competition between Kerr broadening and harmonic conversion; the sparse sampling neither locates a sharp transition nor establishes a general monotonic law. The zero-coefficient control omits direct cubic conversion as well as the quadratic response, and a zero-quadratic calculation retaining the cubic conversion terms is needed to complete the strictly matched scan.

A distinctive feature of active waveguides is that frequency conversion changes the energy subsequently supplied by amplification. Summing Eq.~\eqref{eq:harm_balance} over the fundamental modes and neglecting the numerically negligible rejection, one obtains
\begin{equation}
E_{1H}(L)=E_{1H}(0)+G(L)+K_{1H}^{(2)}(L)+K_{1H}^{(3)}(L),
\end{equation}
where $K_{1H}^{(s)}=\sum_{a:j_a=1}K_a^{(s)}$ and $G$ is the cumulative linear energy addition in 1H (losses are absent here). Although the prescribed gain coefficient remains unchanged, $G$ decreases from 22.58~nJ in the control to 21.24, 18.17 and 11.85~nJ at 5, 10 and 20~pm/V. The net nonlinear fundamental energy changes are $-1.173$, $-3.276$ and $-5.526$~nJ, respectively. At 10~pm/V, the 7.68-nJ fundamental output deficit relative to the Kerr-only control comprises 4.40~nJ of reduced gain addition and 3.28~nJ of net nonlinear transfer (about 57 and 43\%). At 20~pm/V, about two-thirds of the 16.25-nJ deficit is associated with the smaller cumulative gain contribution rather than the net nonlinear energy transfer alone. Conversion reduces the energy available for subsequent amplification, which can further limit peak intensity and nonlinear phase accumulation. This accounting is conditional on the prescribed frequency-dependent gain and does not describe a self-consistent response of the population inversion or pump depletion.

The calculated external fundamental energies are 21.36, 19.23, 14.83 and 7.54~nJ in the Kerr-only, reduced-, intermediate- and strong-conversion cases, respectively. Although 5~pm/V yields closer agreement with the measured maximum output energy of 25.7~nJ and FWHM of 305~nm than 20~pm/V does, even the Kerr-only spectrum is narrower than the measured spectrum. The lower coefficient should therefore not be regarded as an experimentally fitted material parameter. The seed spectrum and chirp, effective geometry, gain spectrum and harmonic losses need independent constraints. The blue wing remains weak even with frequency conversion disabled; the competition with harmonic conversion reinforces, but is not required to explain, the modeled short-wavelength limitation.

\subsubsection{Persistence of multimode harmonic structures across conversion regimes}
\label{sec:harm_robustness}
\begin{figure*}[t]
\centering\includegraphics[width=0.94\textwidth]{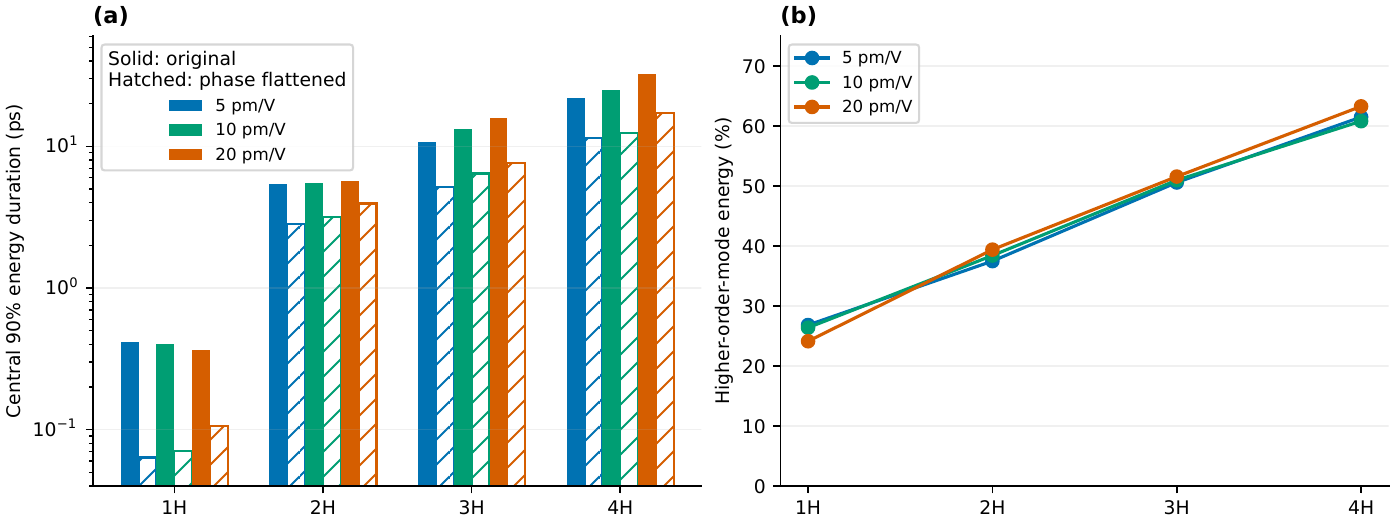}
\caption{Comparison of the spatiotemporal harmonic characteristics for the same grain realization at 5, 10 and 20~pm/V. (a) Central 90\% energy intervals for original and independently phase-flattened modal spectra; (b) fractions of energy in higher-order radial modes. These are conditional deterministic predictions, not ensemble statistics.}
\label{fig:harm_robustness}
\end{figure*}

The higher-order radial-mode fractions at 5~pm/V are approximately 26.8, 37.5, 50.6 and 61.5\% in 1H--4H, respectively; at 10~pm/V they are 26.4, 38.4, 51.0 and 60.8\%, and at 20~pm/V they are 24.1, 39.4, 51.6 and 63.3\% (Fig.~\ref{fig:harm_robustness}). The fractions vary by less than three percentage points in each band across the nonzero coefficients, although the 4H energy changes by a factor of about 280. The modal fraction itself is not strictly monotonic with the quadratic coefficient. Strong fundamental depletion is therefore not necessary for the increasing multimode character seen in these simulations. The transverse nonlinear source profiles, modal overlap integrals, phase mismatch and dispersion remain important even at reduced conversion. The comparison holds for the same launch, geometry, grain realization and radial-mode truncation; it does not establish a universal modal distribution. At 5, 10 and 20~pm/V the fundamental LP$_{01}$ fractions are 73.16, 73.61 and 75.87\%, respectively, compared with 73.00\% in the control. Yet the cumulative cubic energy change of LP$_{01}$ changes from $+41.53$~pJ in the control to $-2.34$, $-53.23$ and $-47.43$~pJ at 5, 10 and 20~pm/V, respectively. Relative fundamental-mode enrichment can thus reflect mode-selective conversion and amplification rather than net cubic transfer into LP$_{01}$; it is not by itself evidence of beam self-cleaning.

At reduced conversion the intervals $T_{90}$ for 2H, 3H and 4H remain 5.39, 10.77 and 21.99~ps, respectively. Even with independent removal of the modal spectral phases they remain 2.81, 5.16 and 11.45~ps. At 10~pm/V the original 2H--4H durations increase to 5.54, 13.31 and 25.21~ps, with phase-flattened durations of 3.19, 6.43 and 12.38~ps. The fundamental $T_{90}$ changes from 414 to 63.6~fs at 5~pm/V and from 405 to 70.7~fs at 10~pm/V under the same idealized phase correction. The higher-harmonic duration increases across the sampled coefficients, unlike the relatively insensitive modal fractions. Long harmonic waveforms therefore persist at reduced conversion, consistent with distributed generation, interband walk-off and structured spectral amplitudes rather than strong fundamental depletion alone. The weak 4H signal in this case (23.2~fJ) requires particular care in phase-step and mode-truncation convergence tests.

The absolute harmonic energies are substantially more sensitive to conversion strength than their modal fractions. For the three nonzero coefficients, the effective logarithmic slopes $s_j=\ln[E_{jH}(d_2)/E_{jH}(d_1)]/\ln(d_2/d_1)$ for 2H--4H are 1.47, 3.09 and 4.59 between 5 and 10~pm/V, decreasing to 0.73, 1.96 and 3.54 between 10 and 20~pm/V. For comparison, an undepleted fixed fundamental with purely sequential quadratic conversion would give $E_{jH}\propto d_{\rm rms}^{2(j-1)}$, provided all other propagation parameters are fixed. The observed sub-reference slopes are consistent with depletion, reduced gain addition and interacting conversion pathways, not a universal scaling law. The cumulative quadratic and cubic transfers are not independent pathway efficiencies. At 10~pm/V, the 4H output energy changes by only 0.47\% between the two finest steps, but the separate net transfers change substantially and compensate each other. Their magnitudes, and the sign of the small cubic contribution over the three resolutions, are not established as converged. Matched controls with and without the cubic three-to-one terms and quadratic coupling are required to identify their roles. For structured harmonic spectra, RMS widths and energy intervals complement the threshold-sensitive FWHM. Independent grain realizations and enlargement of the radial-mode basis are required to test the generality of the modal and temporal trends.

\subsubsection{Relation to bulk supercontinuum generation}
\label{sec:bulk_comparison}
The calculated competition with harmonic conversion should not be interpreted as a general suppression of SC by the quadratic response. In the bulk experiments of Refs.~\cite{Suminas2019,Vasilyev2019,Vasilyev2021}, broadening and overlap of the harmonic bands extend the overall continuum. In our measurements the fundamental and the observed harmonics remain distinct within the available spectral coverage (Fig.~\ref{fig:4HarmonicsSpectra}); the four-band calculations address energy exchange in that regime. In particular, the fundamental blue-wing metric $E_b$ does not measure the energy of the entire multi-band spectrum. Increasing $d_{\rm rms}$ can increase the total harmonic energy while reducing $E_b$ (Table~\ref{tab:harm_competition}).

In the closely related bulk Cr:ZnS amplifier of Ref.~\cite{Vasilyev2021}, three-cycle pulses near 2.4~$\mu$m with about 15~nJ seed energy were amplified in a 9-mm crystal to about 50~nJ. The reported 19-fs duration refers to the recompressed fundamental output. The study identified a regime in which thermal focusing and compensation of the negative input chirp occur near the same longitudinal position, favoring intense spatial-temporal compression. In the numerical model of that experiment the 9-mm length was insufficient for the same broadening without the thermal effect. By contrast, our nominal incident seed is 3~nJ and 49~fs at 2.316~$\mu$m, with 2.55~nJ coupled into the geometry-C model. A transform-limited sech-squared pulse of this guided energy and duration has total input peak power $P_0=0.8814 E/\tau_{\rm FWHM}\simeq46$~kW, shared among the excited modes. This is a nominal estimate, not a measurement of local intensity. The measured maximum amplifier output is approximately 25.7~nJ externally; neither the output energy nor the post-compression duration specifies the peak intensity reached within the guide. In our calculations the fixed index profile, normal dispersion, intermodal walk-off and distributed gain constrain the nonlinear evolution. For the fundamental mode, interband walk-off alone gives initial overlap lengths of only 264, 89 and 41~$\mu$m for 2H--4H, as discussed above. This walk-off also occurs in bulk ZnS; it is the combination with guided-mode dispersion and excitation that distinguishes the present geometry.

Bulk simulations have also established that random quasi-phase matching can generate complex spatial profiles and extended, difficult-to-compress waveforms \cite{Gu2020,Gu2021}. Our contribution is the guided-mode-resolved characterization of these structures and their persistence at different conversion strengths in the prescribed active guide, not the discovery of extended harmonic waveforms in polycrystals.

These differences in operating conditions preclude attribution of the contrasting spectra to multimodality alone. In particular, thermal modification of the inscribed confinement has not been measured or modeled, and the four-band representation excludes several processes relevant to a merged continuum (Sec.~\ref{sec:harmonic_model}). A direct test of the spatial contribution requires matched guided input energy and temporal field with different launch-mode populations, retaining the same propagation basis, together with a record of peak local intensity and nonlinear phase accumulation [Eq.~\eqref{eq:accumulated_phase}]. A pure LP$_{01}$ launch with all propagation modes retained, compared with the original Gaussian projection at the same guided energy, would provide such a control. At fixed effective area and $\beta_2$, the initial characteristic lengths of a transform-limited sech pulse satisfy $L_{\rm NL}\propto T_0/E$ and $L_D\propto T_0^2$, so $L_D/L_{\rm NL}\propto ET_0$. Shortening the pulse at fixed energy raises the peak power but shortens the dispersion length even faster; it need not increase the accumulated nonlinear interaction. The measured seed spectrum, input chirp (including negative GDD in normal dispersion), and guided energy therefore deserve separate tests before inferring a mechanism from the bulk comparison. The pump-dependent index profile is also unknown. The present results therefore support a configuration-specific explanation rather than a general limitation on SC generation in ZnS.

\subsection{Coherent multicolor output as a design objective}
\label{sec:coherent_design}
\begin{figure*}[t]
\centering\includegraphics[width=0.99\textwidth]{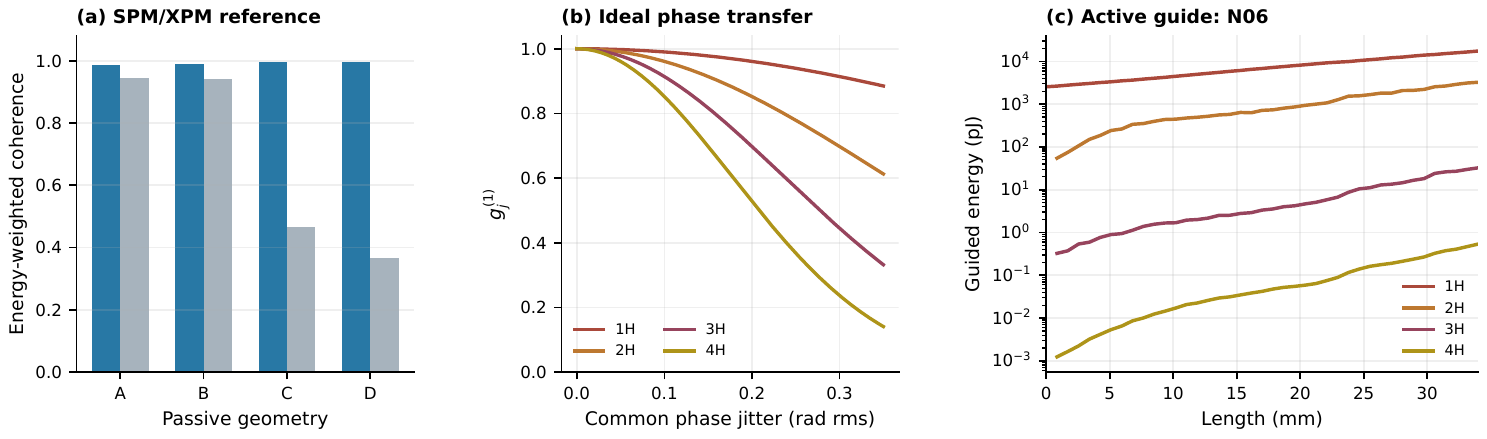}
\caption{Existing numerical evidence and an analytical reference for source design. (a) Energy-weighted coherence of the whole fundamental band (dark bars) and of the portion below 2~$\mu$m (light bars), calculated from the 14-mm passive SPM/XPM ensembles in Table~\ref{tab:reference} (clipped distinct-pair estimator). The blue-wing estimates in C and D are uncertain because the energy is near the injected noise floor. (b) Ideal common-phase multiplication, $\exp(-j^2\sigma_\phi^2)$, for harmonic order $j$; these curves are analytical, not simulated harmonic coherence. (c) Guided harmonic energies along the active 34-mm guide, calculated in the deterministic N06 run ($d_{\rm rms}=10$~pm/V, 1.25-$\mu$m step). The curves are total energies, not coherent energies or calibrated experimental powers.}
\label{fig:coherence_length}
\end{figure*}

The distinction between reproducible optical fields and broad spectra is essential for an amplifier--frequency synthesizer. The existing passive SPM/XPM ensembles (Fig.~\ref{fig:coherence_length}a and Appendix~\ref{app:coherence}) yield whole-band $\mathcal C=0.9858$--0.9963 at 14~mm under 4\% rms energy fluctuations and fixed input optical and modal phases. The corresponding coherence-weighted fractions within the blue wing, $Q_b^{\rm coh}/Q_b$, are 0.943, 0.940, 0.466 and 0.365 for A--D; the last two are uncertain near the noise floor. High whole-band coherence therefore need not imply a useful coherent newly generated wing. These data are a conditional reference for fundamental propagation; neither the active four-band coherence nor an improvement relative to bulk Cr:ZnS is established by them. The numerical overlap in Eq.~\eqref{eq:step_overlap} is likewise not a statistical coherence measurement.

For the active guide, a suitable absolute performance measure is the coherent guided energy in band $j$,
\begin{align}
E_{j}^{\rm coh}(z)&=\int\sum_m\left|\langle W_{j,m}(f,z)\rangle\right|^2df,\label{eq:coherent_energy}\\
\mathcal C_j(z)&=E_j^{\rm coh}(z)/\langle E_{jH}(z)\rangle .
\end{align}
Here $W_{j,m}$ is the power-normalized modal Fourier amplitude, with $\int |W_{j,m}|^2df$ equal to the modal energy. For finite ensembles, the numerator in Eq.~\eqref{eq:coherent_energy} can be estimated by integrating the distinct-shot cross products, $\sum_m(|\sum_s W_{j,m}^{(s)}|^2-\sum_s|W_{j,m}^{(s)}|^2)/[N_s(N_s-1)]$. Unlike the clipped reference diagnostic, the signed integral avoids an artificial positive floor; individual weak-band estimates may be negative within statistical uncertainty. A longer amplifier may deliver more coherent energy even if $\mathcal C_j$ decreases. Both quantities must therefore be reported, along with the mean energy, spectral coherence and energy fluctuations.

Harmonic phase transfer is a separate question. For a fixed conversion structure and ideal harmonic multiplication, $\phi_j=j\phi_1+\theta_j$ with constant conversion phase $\theta_j$. A Gaussian common input phase jitter of rms $\sigma_\phi$ then gives $g_j^{(1)}=\exp(-j^2\sigma_\phi^2)$ (Fig.~\ref{fig:coherence_length}b). This relation follows from the charge-$j$ phase symmetry of the resonant model for an otherwise fixed input. It does not predict coherence under energy, timing or relative modal-phase fluctuations. With a fixed, nonzero reference projection $c_j^{(s)}=\sum_m\int W_{j,m}^{\mathrm{ref}*}W_{j,m}^{(s)}df$, the distribution of $\arg c_j^{(s)}-j\arg c_1^{(s)}$ tests shot-to-shot stability of the projected interband conversion phase. A normalized phase-factor mean, or its distinct-pair squared estimate, can quantify this stability; reference projections close to zero cannot define reliable phases. Stationary grain disorder need not induce shot-to-shot phase noise, although it can produce complex deterministic spectral phases \cite{Gu2021}. For quantitative tests we propose matched 32-shot ensembles (then a larger sample or split-ensemble check) at 4\% energy jitter, followed by relative launch-mode phase jitter of 0.1--0.2~rad, keeping the grain realization and prescribed gain fixed. A matched gain-disabled calculation with identical launch, length and grain realization can further separate the gain contribution to coherent energy from conversion alone. The active ensemble is not yet evaluated. It should be distinguished from the passive reference noise protocol, since spontaneous emission and other amplifier noise sources are not yet included.

\subsection{Interaction length and wavelength: design implications}
\label{sec:design_length}
The measured fundamental widths of 193 and 305~nm for the 13.4- and 34-mm active guides, respectively, indicate stronger broadening in the longer experimental device. Figure~\ref{fig:coherence_length}c illustrates the benefit of distributed amplification for harmonic generation in the deterministic intermediate-conversion case: between 17 and 34~mm, the fundamental guided energy rises from 6.82 to 17.45~nJ, the second harmonic from 0.718 to 3.253~nJ, and the fourth harmonic from about 42 to 536~fJ. This is an illustration of increasing harmonic energy under the specified gain, not a demonstration of increasing coherence with length. Nor does the calculation identify an optimum: longer propagation increases dispersive spreading, interband and intermodal walk-off, and the importance of loss and gain saturation. The existing 50-mm passive sample has only about 11\% best total transmission; the focusing dependence in Fig.~\ref{fig:exp_passive_char}(b) demonstrates that the launch configuration matters, without isolating coupling from distributed losses. The cascaded and external-plate comparisons (Fig.~\ref{fig:exp_architectures}) further motivate integration, but they do not establish an optimum active length or a controlled efficiency comparison. Shorter passive guides (approximately 5--15~mm) with improved coupling and chirp control are therefore a practical complementary route; their optimum length is not established.

A 50-mm active extension is an informative fixed-gain sensitivity test, with the 34-mm gain calibration retained and the same initial grain sequence. Its prediction cannot be interpreted as the output of a realizable 50-mm amplifier without pump absorption, pump depletion, gain saturation, and wavelength-dependent losses. In addition to deterministic energies, coherent energies $E_j^{\rm coh}(z)$ should be compared at common saved sections, including 13.6, 20.4 and 34~mm in the existing sampling grid and prospective 42 and 50~mm sections. Here 13.6~mm is a nearby sampled length, not the measured 13.4-mm device. Modal-basis enlargement and independent temporal-grid/phase-resolved checks remain necessary for quantitative design. An equal-guided-energy LP$_{01}$ launch control would test whether increased spatial concentration improves the usable output.

A second design variable is the excitation wavelength. The 1550-nm CW pump in the active amplifier is distinct from a 1.5--1.55-$\mu$m femtosecond seed. The latter would initially be considered in passive undoped ZnS, because the Cr$^{2+}$ gain model around 2.35~$\mu$m cannot be transferred to this wavelength. Its nominal 2H, 3H and 4H at 1550~nm are 775, 517 and 388~nm (at 1500~nm: 750, 500 and 375~nm). Table~\ref{tab:wavelength_design} gives bulk material scales derived from the same Sellmeier equation used in the model. For 49-fs transform-limited pulses, shorter wavelengths have stronger normal dispersion, shorter SHG temporal-overlap length and smaller bulk coherence length; the assumed 30-$\mu$m grain distribution should not automatically be retained as an optimum. A longer passive guide is consequently not an automatic advantage. The near-UV fourth harmonic lies outside the current 405-nm model boundary. A prospective telecom-wavelength calculation requires verified dispersion, absorption and nonlinear coefficients and finer temporal sampling (at 1550~nm the current cubic sampling condition is not satisfied by $\Delta t=2$~fs). It is not a result of the present four-band simulations.

\begin{table}[!t]
\centering\small
\caption{Bulk ZnS design scales from the Sellmeier relation in Sec.~\ref{sec:model}. $L_D=(49\,\mathrm{fs}/1.763)^2/|\beta_2|$; the temporal overlap length uses 49~fs and the bulk 1H--2H group-delay mismatch; $L_c=\pi/|k(2\omega_0)-2k(\omega_0)|$. No modal or thermal corrections.}
\label{tab:wavelength_design}
\begin{tabular}{l r r r}
\hline
Seed ($\mu$m)& 2.316 & 1.550 & 1.500\\\hline
$\beta_2$ (fs$^2$/mm) &126.4&227.3&237.0\\
$L_D$ (mm)&6.11&3.40&3.26\\
1H--2H delay (fs/mm)&185.9&475.9&515.4\\
Overlap ($\mu$m)&264&103&95\\
$L_c$ ($\mu$m)&27.73&8.53&7.69\\\hline
\end{tabular}
\end{table}

Finally, the existing pump and seed wavelengths are close to a 3:2 frequency relationship: doubling 1550~nm yields 775~nm, whereas tripling 2316~nm yields 772~nm. Exact equality of the carrier frequencies would require a pump wavelength of 1544~nm. Given adequate spectral overlap, a narrow-linewidth doubled CW reference could be heterodyned with individual teeth of the third-harmonic comb. A measurable beat requires sufficient reference and signal powers, polarization and spatial overlap, optical frequency matching within detection bandwidth, and suitable phase stability. This is a prospective experiment for frequency transfer, not evidence of a detected beat, mutual phase locking or carrier-envelope-offset stabilization. The CW pump is not propagated in the present four-band model.

\FloatBarrier
\raggedbottom
\section{Conclusion}
A laser-inscribed Cr:ZnS guide can integrate optical amplification, fundamental spectral broadening and generation of harmonically related near-infrared and visible bands within one element. The measured 34-mm active guide broadens the seed from 174 to 305~nm, and the experiment records distinct second, third and fourth harmonic bands. The guided-mode calculations show why these functionalities must be optimized jointly: coherent intermodal exchange does not by itself ensure short-wavelength generation, and strong harmonic conversion depletes the fundamental and reduces subsequent energy addition by the prescribed gain. Reduced conversion permits multicolor generation with little change in fundamental broadening. The higher-order radial-mode content and extended temporal profiles of the harmonics persist across the assumed conversion strengths. Longitudinal-step refinement at 10~pm/V supports the optical observables, but separate cumulative quadratic and cubic energy transfers remain sensitive to the numerical step.

The passive SPM/XPM ensembles illustrate conditional preservation of high whole-band coherence, with less reliable coherence in extremely weak spectral wings. Establishing coherent frequency synthesis in the active device requires statistical full-FWM and harmonic-phase tests, calibrated band powers and realistic seed and gain data. Absolute coherent energy and projected interband phase stability provide practical criteria for these tests. The measured trend between 13.4 and 34~mm and deterministic longitudinal growth motivate a 50-mm active sensitivity calculation, not an established optimum. Shorter, efficiently coupled passive converters and telecom-wavelength excitation are complementary options. These design prospects distinguish the permanently inscribed architecture from the successful bulk ZnS and Cr:ZnS SC sources \cite{Suminas2019,Vasilyev2019,Vasilyev2021}, without claiming a material-wide SC limit or a demonstrated improvement in coherence over bulk sources.

\FloatBarrier
\appendix
\section{Reference coherence calculations}
\label{app:coherence}
\subsection{Reference spectral coherence (SPM/XPM)}
\begin{figure*}[t]
\centering\includegraphics[width=0.86\textwidth]{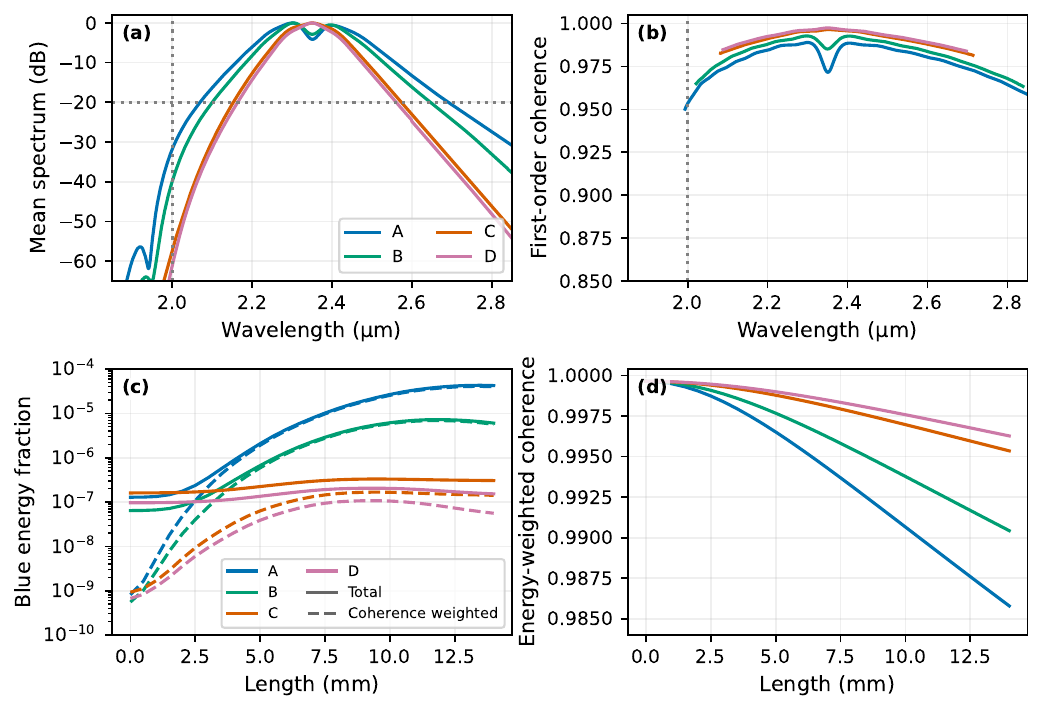}
\caption{SPM/XPM reference ensembles for A--D: averaged output spectra, first-order multimode coherence, blue-energy fraction and coherence-weighted fraction, and energy-weighted coherence versus propagation length. The plotted coherence excludes weak spectral regions for visualization.}
\label{fig:new_coherence}
\end{figure*}
The output spectra in Fig.~\ref{fig:new_coherence} show progressively narrower outer $-20$-dB intervals from A to D (620, 546, 420 and 395~nm). Case A generates the broadest wings because its small effective area and strong fundamental-mode excitation favor nonlinear phase accumulation. The additional XPM in the larger guides does not offset their reduced intensities under the chosen launch. This is a comparison of geometries and launch projections together, not an independent test of the number of modes. Deliberately engineered higher-order-mode excitation can produce different results, as demonstrated in microstructured fiber designs \cite{Laegsgaard2025}.

None of the four spectra has a substantial fundamental continuum below 2~$\mu$m. For A, $Q_b=4.24\times10^{-5}$ corresponds to approximately 0.64~pJ at 14~mm. B generates about seven times less relative blue energy. C and D are near the injected noise background: their input blue fractions are $1.60\times10^{-7}$ and $9.62\times10^{-8}$, respectively. Their output fractions cannot establish useful short-wavelength generation; comparisons at this level require noise-free and numerical-resolution controls.

At 4~mm, $\mathcal C$ ranges from 0.9975 to 0.9992; at 14~mm it ranges from 0.9858 to 0.9963. The modest decline is strongest for A. These results do not imply drastic decoherence or incoherent continuum formation. For small Gaussian energy fluctuations, writing the spectral phase as $\phi_m(E)\simeq\phi_m(E_0)+(\partial_E\phi_m)\delta E$ and neglecting amplitude variations yields
\begin{equation}
g_m^{(1)}\simeq \exp[-\sigma_E^2(\partial_E\phi_m)^2].
\end{equation}
This approximate relation illustrates how stronger nonlinear phase modulation can reduce coherence; it is not a fit to the numerical ensembles. Recent normal-dispersion experiments explicitly investigate amplitude-to-phase noise transfer \cite{Marcadier2026}. The higher coherence of C and D accompanies weaker spectral transformation and should not be interpreted as an intrinsic advantage of multimode excitation. Coherence-weighted blue energy is a complementary performance measure but is uncertain near the noise floor.

\subsection{Reference spatial coherence and outlook}
\begin{figure*}[t]
\centering
\includegraphics[width=0.49\textwidth]{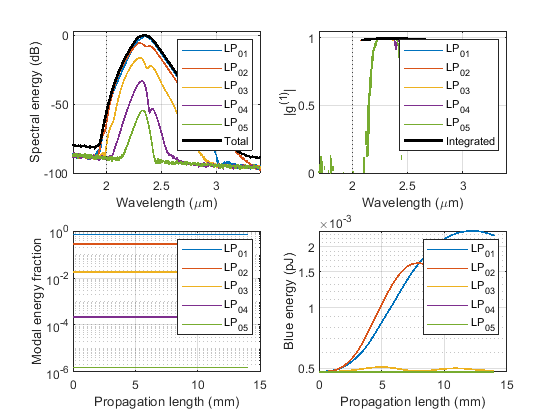}\hfill
\includegraphics[width=0.49\textwidth]{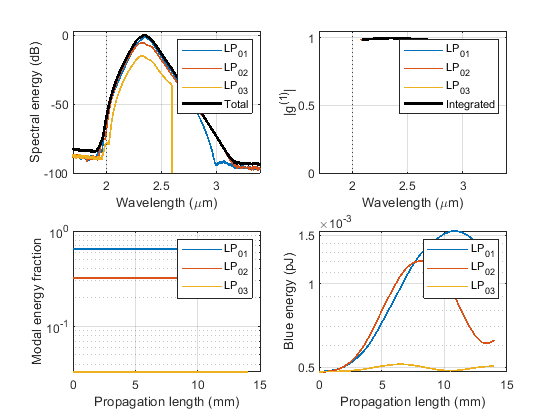}
\caption{Individual modal spectra, modal coherence, energy fractions and blue-energy contributions from the supplied statistical diagnostics for case C (left) and case D (right). Weak spectral regions and finite-ensemble coherence estimates require caution.}
\label{fig:individual}
\end{figure*}
The individual-mode diagnostics (Fig.~\ref{fig:individual}) show that the spatially integrated spectrum can obscure weak modal features and coherence minima. Modal energy fractions are nearly invariant during passive propagation, as required by the phase-only model except for rejected energy. The effective spatial rank is close to unity in the significant spectral band. In A and B this may largely reflect fundamental-mode dominance, but in C and D the substantial LP$_{02}$ contribution makes the rank-one tendency a meaningful indicator of correlations under the fixed launch. For comparison, mutually incoherent modes with the same input energy fractions would have an energy-integrated participation ratio $1/\sum_m f_m^2$ of approximately 1.73 in C and 1.92 in D (not a frequency-resolved prediction). The spatial rank is distinct from the optical coherence between successive pulses. Experiments on graded-index multimode fibers \cite{Li2025} provide a complementary context, although their dispersion and nonlinear dynamics differ from those here. Robustness to pointing, polarization and modal-phase noise is not tested.

These statistical results apply only to Eq.~\eqref{eq:phase_only}. The deterministic FWM calculations above establish energy redistribution but do not establish its shot-to-shot reproducibility. A direct comparison using Eq.~\eqref{eq:full_fwm} and identical noise seeds, followed by relative modal-phase and spatial-launch fluctuations, is the next step. Alongside $g_{\rm MM}^{(1)}$, $M_{\rm eff}$ and $Q_b^{\rm coh}$, the variance of $K_m$ and its covariance with $E_b$ can help identify whether modal energy exchange is associated with blue-wing fluctuations, without implying causality from correlation alone.

\FloatBarrier

\vspace{1em}
\noindent\textbf{Funding.} This work was supported by Norges Forskningsr\aa d (Projects No.~303347, UNLOCK, and No.~326503, MIR) and ATLA Lasers AS.

\vspace{1em}
\noindent\textbf{Acknowledgments.} The authors acknowledge using the IDUN NTNU scientific computing infrastructure.

\vspace{1em}
\noindent\textbf{Disclosures.} The authors declare no conflicts of interest.


\begin{thebibliography}{99}
\setlength{\emergencystretch}{1em}
\bibitem{Dudley2006} J.~M. Dudley, G. Genty, and S. Coen, “Supercontinuum generation in photonic crystal fiber,” \textit{Rev. Mod. Phys.} \textbf{78}, 1135–1184 (2006).
\bibitem{Klein1986} C.~A. Klein, “Room-temperature dispersion equations for cubic zinc sulfide,” \textit{Appl. Opt.} \textbf{25}, 1873–1875 (1986).
\bibitem{Adair1989} R. Adair, L.~L. Chase, and S.~A. Payne, “Nonlinear refractive index of optical crystals,” \textit{Phys. Rev. B} \textbf{39}, 3337–3350 (1989).
\bibitem{BaudrierRaybaut2004} M. Baudrier-Raybaut, R. Ha\"{\i}dar, Ph. Kupecek, Ph. Lemasson, and E. Rosencher, “Random quasi-phase-matching in bulk polycrystalline isotropic nonlinear materials,” \textit{Nature} \textbf{432}, 374–376 (2004).
\bibitem{Suminas2019} R. Šuminas, A. Marcinkevičiūtė, G. Tamošauskas, and A. Dubietis, “Even and odd harmonics-enhanced supercontinuum generation in zinc-blende semiconductors,” \textit{J. Opt. Soc. Am. B} \textbf{36}, A22–A27 (2019).
\bibitem{Vasilyev2019} S. Vasilyev, I. Moskalev, V. Smolski, J. Peppers, M. Mirov, V. Fedorov, D. Martyshkin, S. Mirov, and V. Gapontsev, ``Octave-spanning Cr:ZnS femtosecond laser with intrinsic nonlinear interferometry,'' \textit{Optica} \textbf{6}, 126--127 (2019).
\bibitem{Vasilyev2021} S. Vasilyev, J. Gu, M. Mirov, Y. Barnakov, I. Moskalev, V. Smolski, J. Peppers, M. Kolesik, S. Mirov, and V. Gapontsev, ``Low-threshold supercontinuum generation in polycrystalline media,'' \textit{J. Opt. Soc. Am. B} \textbf{38}, 1625--1633 (2021). \href{https://doi.org/10.1364/JOSAB.417485}{doi}.
\bibitem{Gu2020} J. Gu, M.~G. Hastings, and M. Kolesik, ``Simulation of harmonic and supercontinuum generation in polycrystalline media,'' \textit{J. Opt. Soc. Am. B} \textbf{37}, 1510--1517 (2020). \href{https://doi.org/10.1364/JOSAB.388914}{doi}.
\bibitem{Gu2021} J. Gu, A. Schweinsberg, L. Vanderhoef, M. Tripepi, A. Valenzuela, C. Wolfe, T.~R. Ensley, E. Chowdhury, and M. Kolesik, ``Random quasi-phase-matching in polycrystalline media and its effects on pulse coherence properties,'' \textit{Opt. Express} \textbf{29}, 7479--7493 (2021). \href{https://doi.org/10.1364/OE.418198}{doi}.
\bibitem{Sorokin2022} E. Sorokin et al., “All-laser-microprocessed waveguide Cr:ZnS laser,” \textit{Opt. Mater. Express} \textbf{12}, 414–420 (2022).
\bibitem{Demesh2023} M. Demesh, V.~L. Kalashnikov, E. Sorokin, N. Gusakova, A. Rudenkov, and I.~T. Sorokina, “At the threshold of distributed Kerr-lens mode-locking in a Cr:ZnS waveguide laser,” \textit{J. Opt. Soc. Am. B} \textbf{40}, 1717–1725 (2023).
\bibitem{Rudenkov2025} A. Rudenkov, V. L. Kalashnikov, M. Demesh, N. Tolstik, E. Sorokin, and I. T. Sorokina, “Chirped pulse waveguide amplifier,” \textit{Opt. Express} \textbf{33}, 28935–28946 (2025).
\bibitem{Sorokina2004} I. T. Sorokina, “Cr$^{2+}$-doped II–VI materials for lasers and nonlinear optics,” \textit{Opt. Mater.} \textbf{26}, 395 (2004).
\bibitem{SorokinaSorokin2015} I. T. Sorokina and E. Sorokin, “Femtosecond Cr$^{2+}$-based lasers,” \textit{IEEE J. Sel. Top. Quantum Electron.} \textbf{21}, 1601519 (2015).
\bibitem{Xie2016} S. Xie, N. Tolstik, J.~C. Travers, E. Sorokin, C. Caillaud, J. Troles, P. St.~J. Russell, and I.~T. Sorokina, “Coherent octave-spanning mid-infrared supercontinuum generated in As$_2$S$_3$–silica double-nanospike waveguide pumped by femtosecond Cr:ZnS laser,” \textit{Opt. Express} \textbf{24}, 12406–12415 (2016).
\bibitem{Rudenkov2023} A. Rudenkov, V. L. Kalashnikov, E. Sorokin, M. Demesh, and I. T. Sorokina, “High peak power and energy scaling in the mid-IR chirped-pulse oscillator-amplifier laser systems,” \textit{Opt. Express} \textbf{31}, 17820–17835 (2023).
\bibitem{Poletti2008} F. Poletti and P. Horak, “Description of ultrashort pulse propagation in multimode optical fibers,” \textit{J. Opt. Soc. Am. B} \textbf{25}, 1645–1654 (2008).
\bibitem{Wright2015} L.~G. Wright, D.~N. Christodoulides, and F.~W. Wise, “Controllable spatiotemporal nonlinear effects in multimode fibres,” \textit{Nat. Photon.} \textbf{9}, 306–310 (2015).
\bibitem{RudenkovCLEO23} A. Rudenkov, V. L. Kalashnikov, E. Sorokin, M. Demesh, and I. T. Sorokina, “Roadmap to Femtosecond Pulse Power/Energy-Scaling in Mid-Infrared Oscillator-Amplifier Laser Systems,” in \textit{CLEO/Europe-EQEC 2023}, CA-1.1 (2023).
\bibitem{Agrawal} G.~P. Agrawal, \textit{Nonlinear Fiber Optics}, 5th ed. (Academic, 2013).
\bibitem{SnyderLove} A.~W. Snyder and J.~D. Love, \textit{Optical Waveguide Theory} (Chapman and Hall, 1983), Ch. 14.
\bibitem{Perret2019} S. Perret, G. Fanjoux, L. Bigot, J. Fatome, G. Millot, J.~M. Dudley, and T. Sylvestre, “Supercontinuum generation by intermodal four-wave mixing in a step-index few-mode fiber,” \textit{APL Photonics} \textbf{4}, 022905 (2019).
\bibitem{DudleyCoen2002} J.~M. Dudley and S. Coen, ``Coherence properties of supercontinuum spectra generated in photonic crystal and tapered optical fibers,'' \textit{Opt. Lett.} \textbf{27}, 1180--1182 (2002).
\bibitem{Genier2019} E. Genier et al., ``Amplitude noise and coherence degradation of femtosecond supercontinuum generation in all-normal-dispersion fibers,'' \textit{J. Opt. Soc. Am. B} \textbf{36}, A161--A167 (2019).
\bibitem{Laegsgaard2025} J. L\ae gsgaard and F. Poli, ``Microstructured Optical Fiber Designs for Coherent Supercontinuum Generation in Higher-Order Modes,'' \textit{J. Lightwave Technol.} \textbf{43}, 4967--4973 (2025). \href{https://doi.org/10.1109/JLT.2025.3543639}{doi}.
\bibitem{Li2025} J. Li, P. Ryczkowski, J.~M. Dudley, and G. Genty, ``Spatial coherence measurement of supercontinuum generation in graded-index multimode fibers in the anomalous dispersion regime,'' \textit{APL Photonics} \textbf{10}, 106102 (2025). \href{https://doi.org/10.1063/5.0278299}{doi}.
\bibitem{Turpaud2025} V. Turpaud et al., ``Low-power supercontinuum generation in Ge-rich SiGe waveguides from 4 to 13~$\mu$m wavelength,'' \textit{APL Photonics} \textbf{10}, 090804 (2025). \href{https://doi.org/10.1063/5.0270228}{doi}.
\bibitem{Zhang2026} X. Zhang et al., ``Surface-activated bonded Cr:ZnS-on-sapphire: Towards active integrated photonic platform for the mid-infrared,'' \textit{Opt. Laser Technol.} \textbf{194}, 114504 (2026). \href{https://doi.org/10.1016/j.optlastec.2025.114504}{doi}.
\bibitem{Marcadier2026} M. Marcadier, N. Forget, Y. Pertot, and A. Jullien, ``Phase noise properties of supercontinuum generation in all-normal dispersion fibers,'' \textit{Opt. Lett.} \textbf{51}, 369--372 (2026). \href{https://doi.org/10.1364/OL.584092}{doi}.
\bibitem{Rao2026} S. Rao D.~S., A. Rampur, O. Bang, and A.~M. Heidt, ``Ultra-low-noise supercontinuum in normal-dispersion ZBLAN fibers pumped at 1.85~$\mu$m,'' \textit{Opt. Lett.} \textbf{51}, 2344--2347 (2026). \href{https://doi.org/10.1364/OL.591295}{doi}.
\bibitem{Lemoine2026} A. Lemoine et al., ``Second-harmonic generation in polycrystalline zinc sulfide nanowaveguides,'' \textit{Opt. Mater. Express} \textbf{16}, 2804--2812 (2026). \href{https://doi.org/10.1364/OME.600685}{doi}.
\end{thebibliography}
\end{document}